\documentclass[11pt,letterpaper]{article}
\ifdefined\pdfminorversion\pdfminorversion=7\fi
\usepackage[margin=1in]{geometry}
\usepackage[T1]{fontenc}
\usepackage{lmodern}
\usepackage{microtype}
\usepackage{amsmath,amsfonts,amssymb,amsthm}
\usepackage{graphicx,booktabs,placeins}
\usepackage[title]{appendix}
\usepackage[authoryear,round]{natbib}

\usepackage[font=small,labelfont=bf]{caption}
\usepackage[hidelinks,bookmarksnumbered=true]{hyperref}
\hypersetup{
  pdftitle={Optimal testing with evidence selected by opposing experts},
  pdfauthor={Bowen Gang},
  pdfkeywords={Dominant strategy, Hypothesis testing, Order statistic, Selective reporting, Strategic disclosure}
}
\numberwithin{equation}{section}
\theoremstyle{plain}
\newtheorem{proposition}{Proposition}[section]
\newtheorem{theorem}{Theorem}[section]
\newtheorem{corollary}{Corollary}[section]

\newcommand{\E}{\mathbb{E}}
\newcommand{\Prob}{\mathbb{P}}
\newcommand{\one}{\mathbf{1}}
\newcommand{\calA}{\mathcal{A}}
\newcommand{\calB}{\mathcal{B}}
\newcommand{\calX}{\mathcal{X}}
\newcommand{\calY}{\mathcal{Y}}
\newcommand{\Exp}{\mathrm{Exp}}
\newcommand{\Bin}{\mathrm{Bin}}
\newcommand{\Unif}{\mathrm{Unif}}
\newcommand{\Beta}{\mathrm{Beta}}
\newcommand{\logit}{\mathrm{logit}}
\newcommand{\proofpart}[1]{\par\addvspace{6pt}\noindent\textit{#1.}\enspace\ignorespaces}
\newcommand{\proofdone}{\qed\par}

\title{Optimal testing with evidence selected by opposing experts}
\author{Bowen Gang\\[0.6em]
  {\small Department of Mathematical and Statistical Sciences,}\\
  {\small University of Alberta}\\[0.4em]
  {\small\texttt{bgang@ualberta.ca}}}
\date{}

\begin{document}
\maketitle
\setlength{\abovedisplayskip}{7pt plus 2pt minus 3pt}
\setlength{\belowdisplayskip}{\abovedisplayskip}

\begin{abstract}
We consider hypothesis testing when a statistician cannot inspect a full dataset and instead receives at most a fixed number of records from each of two experts with opposing interests, each of whom cherry-picks evidence favourable to their own side. Because the experts search pools of unknown sizes with arbitrary overlap, standard tests lose type~I error control, whereas naive comparisons of cherry-picked records have little power. Yet we show that these opposing interests make valid and powerful inference possible, because each expert's self-interested search automatically calibrates the other's. Within this adversarial framework, we establish the fundamental power limit of any valid dominant-strategy reporting protocol knowing only an upper bound on the ratio of the two pool sizes. Focusing on binary outcomes, we propose a randomized subset-based test that controls the type~I error in finite samples, attains this theoretical power limit, and extends to incomplete search by the opponent. We also develop an exact search protocol that avoids exhaustive enumeration and allows the statistician to verify the assigned random numbers from the submitted records alone. Numerical studies confirm these findings in finite samples.
\end{abstract}

{\small\noindent\textbf{Keywords:} Dominant strategy; Hypothesis testing; Order statistic; Selective reporting; \mbox{Strategic disclosure.}\par}

\section{Introduction}\label{sec:intro}
Suppose two companies dispute whose AI model performs better on open-ended professional tasks, such as clinical question answering or complex code repair. Both models have produced fixed responses on the same large log of historical queries, whose total size is undisclosed for privacy or commercial reasons. Although both companies can inspect the outcomes across the full log, an independent referee sees only the cases they choose to submit. Moreover, because verifying open-ended outputs requires expensive domain expertise, the referee can evaluate at most $k$ cases from each side. Naturally, each company will select the $k$ cases most favourable to its own model. Our goal is to determine what the referee can reliably learn by inspecting at most $k$ cherry-picked cases from each party.

Naive approaches break down immediately in this setting. Simply asking each company to submit $k$ cases where its model outperforms the other reveals almost nothing: in a large log where neither model dominates everywhere, both sides can often find $k$ favourable cases regardless of which model is genuinely better. Even when each evaluated case yields a continuous quality score or a $p$-value, standard hypothesis tests and multiple-testing corrections can lose type~I error control when the total size of the log is unknown. This difficulty lies at the heart of selective disclosure and strategic sample selection \citep{ditillio, gao}, where an analyst who observes only cherry-picked outcomes cannot tell whether extreme evidence reflects a genuine effect or extensive unseen search.

What makes inference possible here is that the two experts have opposing incentives \citep{milgrom}. The single-report case, $k=1$, shows how competition calibrates unknown search. Suppose both sides inspect the same pool of $n$ independent records, summarized by uniform $p$-values $P_1,\ldots,P_n$ under the null hypothesis, with small values favouring the first company. Submitting one record each, the two sides report the minimum $P_{(1)}$ and the maximum $P_{(n)}$. By the distribution of uniform spacings \citep{pyke}, the ratio
\begin{equation}\label{pivot}
 T=\frac{P_{(1)}}{P_{(1)}+1-P_{(n)}}
\end{equation}
is standard uniform under the null hypothesis for every sample size $n$. Searching a larger log pushes both tails outward simultaneously, whereas a genuine advantage for one model can shift the balance towards one tail; the opponent's extreme thus automatically calibrates the proponent's unknown search.

Extending this idea to $k>1$ cases per side raises a subtler statistical question. The most direct generalization is to ask each company for its $k$ most extreme individual cases, namely the $k$ smallest and $k$ largest $p$-values. Although such tail comparisons still cancel the unknown sample size and yield an exact test, they leave substantial power on the table: as we show later, when $k$ grows slowly relative to $n$, any test relying solely on the $k$ individual extremes from each side can miss faint signals that are detectable within the same reporting budget. Under selective reporting, therefore, the protocol by which the referee solicits the $k$ cases matters as much as the test statistic applied afterwards.

In this paper, we study what can be achieved under a budget of $k$ cases per side, from both a theoretical and a methodological perspective. Rather than asking each party for $k$ separate extreme cases, we show that asking for a jointly selected $k$-case subset amplifies modest differences in underlying performance while still calibrating against unknown search. Our main contributions are threefold. First, we establish the fundamental power limit of any valid dominant-strategy reporting protocol when the referee knows only an upper bound on the ratio of the two pool sizes, without knowing either pool size or their overlap. Second, we construct an explicit subset-based test for binary outcomes that controls the type~I error in finite samples, attains this theoretical power limit, adapts to incomplete search by the opponent, and substantially outperforms tests based on $k$ individual extreme cases. Third, because searching over all $k$-case subsets quickly becomes intractable as $k$ grows, we design an exact public lottery that avoids exhaustive search and allows the referee to verify each submission without seeing any unreported records. In Appendix~\ref{sec:graded}, we further extend the entire framework, including finite-sample validity, asymptotic optimality, exact search and numerical studies, to non-binary outcomes.

\section{Related work}\label{sec:related}
Our problem sits at the intersection of selective disclosure, adversarial persuasion, and strategic hypothesis testing. Starting with the single-agent case, several studies examine inference when one party selectively discloses a subset of records from a larger sample. \citet{zhang} analyse simple hypothesis testing when one agent reports a fixed number of observations from a sample of known size, showing that optimal rules need not rank observations individually and can achieve error decaying exponentially in the report size. Laboratory experiments show that recipients discount disclosed outcomes more heavily when the known sample size is larger \citep{farina}, while \citet{gao} studies a Bayesian receiver who updates from the size and composition of a selectively pruned sample. In a frequentist setting without any upper bound on sample size, however, a single expert can never yield power above the nominal level against a mutually absolutely continuous alternative. Adding a second expert with opposing incentives can resolve this impasse if both experts search optimally and the bound on their relative access is sufficiently tight, even with at most $k$ records per expert.

Competition among interested parties has long been studied as a mechanism for extracting information \citep{milgrom}. In litigation models, \citet{froeb} show that opposing presentations can lead a naive jury to the same verdict as a fully informed one, and \citet{ditillio} study strategic sample selection alongside opposing jury challenges that isolate a central order statistic rather than comparing both tails as in~(\ref{pivot}). More recently, \citet{cao} design weighted-average rules for adversarial evidence contests in which institutional weights are chosen by the analyst, while \citet{adversarial} study a sequential partition-and-pick game aimed at distribution estimation. By contrast, we consider frequentist hypothesis testing from simultaneous reports when relative access is an external constraint rather than a design choice, showing that even jointly selected sets of extreme records remain informative.

Our problem also differs from that of \citet{fithian}, who control the type~I error conditional on a test being performed. Here we require uniform control over pool configurations for a fixed hypothesis while the submitted records are strategically curated. For a single analyst who may withhold unfavourable statistics, \citet{kasy} characterize optimal rules via worst-case completions of preregistered tests, \citet{mccloskey} calibrate critical values against threshold-responsive $p$-hacking, and \citet{komiyama} rely on an independent audit sample to detect cherry-picking. In our setting, no independent audit sample is available; instead, calibration comes from an opposing expert who may search the same pool just as strategically.

Finally, a growing literature designs statistical contracts and menus of tests using $e$-values to align incentives in principal-agent testing. \citet{bates} deter null agents through $e$-value rewards, \citet{chen} optimize approval thresholds anticipating strategic participation and sample size, \citet{shi} and \citet{ramdas} construct test menus that handle private information and nuisance parameters, \citet{adaptive} extend deterrence to adaptive stopping, and \citet{multi} study competing applicants with separate null hypotheses. Our two experts instead contest a single shared null hypothesis with directly opposite preferences, allowing us to elicit verifiable subsets without relying on priors or beliefs about the opponent.

\section{Problem formulation and main power bound}\label{sec:model}
\subsection{Experiments and reporting rules}\label{sec:experiments}
Let $Z_1, Z_2, \ldots \in \{0,1\}$ be independent binary records with $\Prob(Z_i=1)=\pi\in(0,1)$, where $Z_i=1$ indicates that a record favours expert A's model and $Z_i=0$ indicates that it favours expert B's model. Two opposing parties, referred to as experts A and B, observe the records indexed by two fixed sets $\calA$ and $\calB$ of sizes $m=|\calA|$ and $n=|\calB|$, with overlap $j=|\calA\cap\calB|$; write $\calX=(Z_i)_{i\in\calA}$ and $\calY=(Z_i)_{i\in\calB}$ for their respective pools. The statistician does not know $\calA$, $\calB$, their sizes $m$ and $n$, or their overlap $j$, but knows an upper bound $R\ge1$ on the ratio $m/n$. We focus on binary records in the main text for clarity; Appendix~\ref{sec:graded} extends the entire framework to non-binary outcomes, and Appendix~\ref{sec:proofs} gives the proofs.

We consider testing the composite null hypothesis $H_0: \pi\le\pi_0$ against the alternative $H_1: \pi>\pi_0$, where $0<\pi_0<1$. Expert A favours rejecting $H_0$, whereas expert B favours retaining it. After the statistician announces a possibly randomized reporting and testing rule, both experts simultaneously submit sets of at most $k$ distinct records from their respective pools, possibly empty. The statistician can authenticate each submitted record, observe its fixed positive integer index $i$, and confirm that the submitting expert had access to it, while observing nothing about unreported records. We refer to any such verifiable subset of size at most $k$ as an \textit{admissible report}. To ensure that record indices cannot themselves serve as statistical evidence, we require the rule to be invariant in distribution under any relabelling of the record indices, with all auxiliary randomization independent of the data; indices thus serve only to authenticate records and match shared entries. Because unreported records are never revealed, the rule evaluates a report using only its own records; in particular, an expert cannot credibly claim how many records it searched or how a submitted record ranks within its full pool.

Let $\mathcal S(\calX)$ and $\mathcal T(\calY)$ denote the finite collections of admissible reports available to experts A and B, and let $\psi(S,T)\in[0,1]$ denote the rejection probability when expert A submits $S$ and expert B submits $T$, where $\psi$ may depend on auxiliary randomization independent of the data. We restrict attention to rules under which each expert has a \textit{weakly dominant} report, meaning that there exist maps $S_*(\calX)\in\mathcal S(\calX)$ and $T_*(\calY)\in\mathcal T(\calY)$, each depending only on that expert's own pool, such that
\[
 \psi\{S_*(\calX),T\}\ge\psi(S,T) \quad\text{and}\quad \psi\{S,T_*(\calY)\}\le\psi(S,T)
\]
for every pair of pools $(\calX,\calY)$, all $S\in\mathcal S(\calX)$, and all $T\in\mathcal T(\calY)$. Under such a rule, each expert has an optimal submission determined solely by its own pool, without needing to form beliefs about the opponent's data or strategy. The next proposition shows that this requirement holds whenever the rule scores each side's report separately and rejects monotonically in the two scores.

\begin{proposition}\label{dominant}
Suppose that $\psi(S,T)=\phi\{g_A(S),g_B(T)\}$ for functions $g_A:\mathcal S(\calX)\to[-\infty,\infty]$ and $g_B:\mathcal T(\calY)\to[-\infty,\infty]$, where $\phi:[-\infty,\infty]^2\to[0,1]$ is non-decreasing in its first argument and non-increasing in its second argument. Then for every realization of $(\calX,\calY)$, any $S_*\in\arg\max_{S\in\mathcal S(\calX)}g_A(S)$ is weakly dominant for expert A and any $T_*\in\arg\max_{T\in\mathcal T(\calY)}g_B(T)$ is weakly dominant for expert B.
\end{proposition}

Writing $v(\calX,\calY)$ for the rejection probability under dominant reporting, we have
\begin{equation}\label{value}
 v(\calX,\calY)=\psi(S_*,T_*)=\max_{S\in\mathcal S(\calX)}\min_{T\in\mathcal T(\calY)}\psi(S,T)
              =\min_{T\in\mathcal T(\calY)}\max_{S\in\mathcal S(\calX)}\psi(S,T).
\end{equation}

For a probability $\pi\in(0,1)$ and pool configuration $(m,n,j)$, let $\E_{\pi;m,n,j}$ denote the expectation when $\Prob(Z_i=1)=\pi$, the pool sizes are $m$ and $n$, and their overlap is $j$, averaging over both the data and any randomization. Given a nominal level $0<\alpha<1$, we say that a measurable dominant-strategy rule $v$ is valid at level $\alpha$ if it controls the type~I error uniformly over the null hypothesis and all admissible pool sizes and overlaps,
\begin{equation}\label{level}
 \sup_{\pi\le\pi_0}\ \sup_{\substack{m,n\ge1,\ m/n\le R\\0\le j\le \min(m,n)}}
 \E_{\pi;m,n,j}\{v(\calX,\calY)\}\le\alpha.
\end{equation}
Let $\mathcal V_k(R,\alpha)$ denote the class of all such valid rules with reporting budget $k$ per expert, size-ratio bound $R$, and nominal level $\alpha$. Whenever expert B plays its dominant report $T_*$, (\ref{level}) guarantees type~I error control regardless of how expert A selects its submission, since $\psi(S,T_*)\le\psi(S_*,T_*)=v(\calX,\calY)$ for every $S\in\mathcal S(\calX)$.

Within $\mathcal V_k(R,\alpha)$, our goal is twofold: first, to characterize the highest power achievable under an alternative $\pi>\pi_0$ uniformly across all unknown overlaps $j$ between the two pools; and second, to construct an explicit reporting and testing rule in $\mathcal V_k(R,\alpha)$ that attains this power limit while controlling the type~I error in finite samples.

\subsection{A power bound}\label{sec:powerbound}
When only expert A reports and the sample size is unbounded, no valid test can achieve power exceeding $\alpha$ against any alternative $\pi\in(\pi_0,1)$. With two opposing experts, let $r=\pi_0/(1-\pi_0)$ denote the null odds at the boundary $\pi_0$, and fix an alternative $\pi\in(\pi_0,1)$. To characterize the large-sample power limit, consider a sequence of pool sizes with $m_n/n\le R$ and $m_n/n\to\rho\in(0,R]$ as $n\to\infty$. For any rule $v\in\mathcal V_k(R,\alpha)$, define its worst-case power over all possible overlaps by
\[
 \beta_n(v)=\min_{0\le j\le\min(m_n,n)}\E_{\pi;m_n,n,j}\{v(\calX,\calY)\},
\]
and set
\begin{equation}\label{D}
 D=\frac{\rho}{R}\frac{\pi/(1-\pi)}{r},\qquad
 L_\alpha(t)=\frac{\alpha t}{1-\alpha+\alpha t}.
\end{equation}
We now present our first main result, which establishes the sharp asymptotic limit of $\beta_n(v)$ across all rules in $\mathcal V_k(R,\alpha)$.

\begin{theorem}\label{main}
For every fixed $k\ge1$,
\begin{equation}\label{envelope}
 \lim_{n\to\infty}\ \sup_{v\in\mathcal V_k(R,\alpha)}\beta_n(v)
 =L_\alpha\{\max(1,D)^k\}.
\end{equation}
\end{theorem}

When $D\le1$, the right-hand side of (\ref{envelope}) equals $\alpha$: the slack $R/\rho$ in the size-ratio bound outweighs the odds ratio $\{\pi/(1-\pi)\}/r$, so no rule in $\mathcal V_k(R,\alpha)$ can achieve limiting worst-case power above the nominal level. When $D>1$, the definition of $L_\alpha$ in (\ref{D}) implies that the optimal limiting rejection odds equal $\{\alpha/(1-\alpha)\}D^k$.

In the symmetric benchmark with $\pi_0=1/2$ and equal pool sizes $\rho=R=1$, we have $r=1$ and $D=\pi/(1-\pi)$, so (\ref{envelope}) reduces to
\begin{equation}\label{binary}
 \lim_{n\to\infty}\ \sup_{v\in\mathcal V_k(1,\alpha)}\beta_n(v)
 =\frac{\alpha\{\pi/(1-\pi)\}^k}{1-\alpha+\alpha\{\pi/(1-\pi)\}^k}.
\end{equation}
Each additional record permitted per expert thus multiplies the limiting rejection odds by $\pi/(1-\pi)$, whereas if $\rho=1$ and $R\ge\pi/(1-\pi)$, then $D\le1$ and no fixed $k$ guarantees limiting power above $\alpha$. In the next section, we construct an explicit test in $\mathcal V_k(R,\alpha)$ that controls the type~I error in finite samples and attains the bound in Theorem~\ref{main} asymptotically when $D>1$.

\section{A test based on selected sets}\label{sec:procedure}
\subsection{Construction and finite-sample validity}\label{sec:construction}
Call a record eligible for expert A if $Z_i=1$ and eligible for expert B if $Z_i=0$, and allow each expert to cite only records eligible for its side. Each expert is asked to submit an unordered $k$-element subset of eligible records: if A has fewer than $k$ eligible records, A concedes and the null hypothesis is not rejected; by contrast, to ensure that B can always submit a $k$-element set even with fewer than $k$ eligible records, we augment B's pool with $k$ dummy entries, called blanks.

Let $X=|\{i\in\calA:Z_i=1\}|$ and $Y=|\{i\in\calB:Z_i=0\}|$ be the unobserved numbers of eligible real records in the two pools. Write $C(x,k)$ for the number of $k$-element subsets of $x$ objects. Expert A can form $A_k=C(X,k)$ eligible unordered $k$-element subsets, while expert B can form $B_k=C(Y+k,k)$ eligible unordered $k$-element subsets. To compare these unobserved counts without seeing the full pools, the statistician equips experts A and B with two independent public `lottery' rules, one for each side. Every unordered $k$-element subset of records on A's side, or of records and blanks on B's side, entitles the expert to an independent $\Exp(1)$ random number, independent of the data and of the other side. Thinking of each eligible $k$-set as a lottery ticket, expert A holds $A_k$ tickets and expert B holds $B_k$ tickets, so the side with more eligible $k$-sets is more likely to draw a smaller minimum number. Each expert evaluates its eligible $k$-sets and submits the one carrying the smallest random number, with B identifying any blanks used.

Denote the submitted random numbers by $T_A$ and $T_B$, recall the boundary null odds $r=\pi_0/(1-\pi_0)$, and define the test statistic
\begin{equation}\label{rule}
 P_{\mathrm{set}}=\frac{(Rr)^k T_A}{(Rr)^k T_A+T_B},
\end{equation}
setting $P_{\mathrm{set}}=1$ if expert A concedes.

\begin{theorem}\label{finite}
Under the independent binary model with $m/n\le R$ and the composite null hypothesis $H_0: \pi\le\pi_0$, when expert B submits its minimum-number $k$-set, $P_{\mathrm{set}}$ in (\ref{rule}) is a valid $p$-value for every admissible report by expert A, at every pair of sizes $(m,n)$ satisfying $m/n\le R$ and every overlap $j$.
\end{theorem}

If ties are possible, neither expert may cite a tied record. As shown in Appendix~\ref{sec:graded}, Theorem~\ref{finite} extends to independent, identically distributed comparisons when $\pi$ denotes A's win probability conditional on a decisive outcome and $R$ bounds the ratio of the original pool sizes, including ties.

Upon receiving the two submissions, the statistician verifies only that the submitted records are eligible and confirms their assigned random numbers $T_A$ and $T_B$, without observing any unreported records. An invalid submission by A counts as a concession, while an invalid submission by B defaults to the all-blank set. Neither expert therefore has any incentive to include ineligible records in its draws, since submitting an ineligible $k$-set fails verification and cannot improve on the prescribed strategy. To prevent an expert from drawing repeatedly with the same $k$ records until a favourable number appears, each distinct unordered $k$-set of record indices on A's side, or of record indices and blank labels on B's side, is assigned a single random number drawn once and fixed before reporting. Because $P_{\mathrm{set}}$ is increasing in $T_A$ and decreasing in $T_B$, Proposition~\ref{dominant} implies that submitting the eligible $k$-set with the smallest random number is weakly dominant for both experts.

One might wonder why expert B's pool is augmented with $k$ blanks, and whether adding them sacrifices power. The blanks are essential for finite-sample validity when B's pool contains few favourable records. Specifically, in a common pool of $k$ independent records at $\pi=\pi_0$, all $k$ records favour expert A with probability $\pi_0^k>0$, leaving expert B with zero eligible real records. If B had fewer than $k$ blanks and an absent report from B awarded A a $p$-value of zero whenever A could report, then the test would reject with probability at least $\pi_0^k$ at every significance level, violating validity. At the same time, for fixed $k$, the ratio $C(Y,k)/C(Y+k,k)$ approaches one as $Y$ grows, so the power cost of the $k$ blanks vanishes in large pools.

When both experts inspect the same pool, so that $\calA=\calB$ and we may take $R=1$, finite-sample validity does not require the records to be independent or identically distributed. Instead, writing $Z_{-i}$ for all records in the pool other than $Z_i$, it suffices that each record satisfies the conditional null bound
\begin{equation}\label{condition}
 \Prob(Z_i=1\mid Z_{-i})\le\pi_0
 \quad\text{almost surely}
\end{equation}
for every $i\in\calA$. Condition (\ref{condition}) holds automatically when the records are independent with $\Prob(Z_i=1)\le\pi_0$, and more generally permits arbitrary dependence and heterogeneity across records as long as no record favours expert A with probability exceeding $\pi_0$ given the rest of the pool. For instance, in a matched-pairs experiment with one untied comparison per pair, independent fair randomization of treatment labels within each pair ensures (\ref{condition}) with $\pi_0=1/2$ under the sharp null of no effect, even when outcomes are correlated across pairs.

\begin{proposition}\label{flip}
Suppose $\calA=\calB$ and (\ref{condition}) holds. Setting $R=1$, when expert B submits its minimum-number $k$-set, $P_{\mathrm{set}}$ in (\ref{rule}) is a valid finite-sample $p$-value for every admissible report by expert A.
\end{proposition}

Having established finite-sample validity, we now show when the set-based test (\ref{rule}) asymptotically attains the sharp power bound of Theorem~\ref{main}.

\begin{theorem}\label{opt}
Under the setting of Theorem~\ref{main} with $D>1$, for every fixed $k\ge1$,
\begin{equation}\label{optlim}
 \lim_{n\to\infty}\ \min_{0\le j\le\min(m_n,n)}
 \Prob_{\pi;m_n,n,j}(P_{\mathrm{set}}\le\alpha)
 =L_\alpha(D^k).
\end{equation}
\end{theorem}

Intuitively, because the counts of eligible records concentrate around their means regardless of how the two pools overlap, the numbers of eligible $k$-sets on the two sides grow in the ratio $\{\rho\pi/(1-\pi)\}^k$. Rescaling expert A's submitted number by $(Rr)^k$ in (\ref{rule}) converts this count ratio into an effective odds factor of $D^k$, matching the optimal limit in Theorem~\ref{main} uniformly over all overlaps $j$. When $D\le1$, the upper bound in Theorem~\ref{main} equals $\alpha$ and is trivially achieved by ignoring the data and rejecting with probability $\alpha$.

\subsection{Incomplete search by the opponent}\label{sec:coverage}
Theorem~\ref{finite} and Proposition~\ref{flip} guarantee finite-sample type~I error control whenever expert B submits its minimum-number $k$-set, regardless of how expert A selects its report. If expert B searches only part of its pool, however, $T_B$ tends to be larger than the true minimum, which can inflate the type~I error above $\alpha$. For instance, if expert A searches all $m$ of its records while expert B searches only a subset of size $s=\lceil cn\rceil$ for some fraction $0<c<1$, then the ratio of their searched pool sizes increases from $m/n\le R$ to $m/s\le R/c$. Without adjusting for this larger ratio, the null rejection probability can exceed $\alpha$.

To quantify this loss, fix a known coverage fraction $0<c\le1$ and suppose that expert B is guaranteed to search at least a fixed subset $\calB_c\subseteq\calB$ of size at least $\lceil cn\rceil$, chosen before the data and random numbers are drawn. The statistician knows $c$ but does not observe $\calB_c$. Let $\mathcal V_k^{(c)}(R,\alpha)$ denote the class of dominant-strategy rules that keep the type~I error at most $\alpha$ for every such subset, every A report and every B report $T$ satisfying
\[
 \psi(S,T)\le\psi(S,T_c^*)\quad\text{for every admissible }S,
\]
where $T_c^*$ is B's dominant report on $\calB_c$. We continue to measure power by $\beta_n(v)$ under full search by both experts.

\begin{theorem}\label{coverage}
Under the assumptions of Theorem~\ref{main}, for every fixed $k\ge1$ and $0<c\le1$,
\[
 \lim_{n\to\infty}\ \sup_{v\in\mathcal V_k^{(c)}(R,\alpha)}\beta_n(v)
 = L_\alpha\{\max(1,cD)^k\}.
\]
Moreover, if a rule is required to control the type~I error at level $\alpha$ for every report by A even when expert B submits no real records at all, then its power under dominant reporting cannot exceed $\alpha$ for any $\pi\in(\pi_0,1)$, any pool sizes $(m,n)$, and any overlap $j$.
\end{theorem}

To attain the bound in Theorem~\ref{coverage}, we adjust the size ratio. Because the searched subset $\calB_c$ has size $s\ge cn$, the ratio of searched pool sizes satisfies $m/s\le R/c$. Replacing $R$ by $R/c$ in our set test therefore restores finite-sample validity by Theorem~\ref{finite} and attains the limiting power $L_\alpha\{(cD)^k\}$ whenever $cD>1$. When $cD\le1$, the upper bound equals $\alpha$, which is trivially achieved by ignoring the data and rejecting with probability $\alpha$. For the second part, validity must hold for every A report even when B submits no real records, for instance when it submits only blanks. In that case the statistician receives evidence only from expert A, and as noted in Section~\ref{sec:powerbound}, no valid test based on one expert's cherry-picked records from a pool of unknown size can achieve power above $\alpha$.

In practice, even on the guaranteed subset $\calB_c$, expert B may use an approximate or randomized search algorithm rather than finding the exact minimum. Let $T_{B,c}^*$ denote the true minimum random number over all eligible $k$-sets formed from $\calB_c$ and B's $k$ blanks. Given known constants $C\ge1$ and $0\le\delta<1$, define the adjusted statistic
\[
 P_{\mathrm{adj}}=\min\left\{1,\ \delta+
 \frac{C(Rr/c)^k T_A}{C(Rr/c)^k T_A+T_B}\right\},
\]
setting $P_{\mathrm{adj}}=1$ if expert A concedes.

\begin{proposition}\label{approx}
Under the independent binary model with $m/n\le R$ and $H_0: \pi\le\pi_0$, suppose that expert B's submitted number $T_B$ satisfies $\Prob_{\pi}(T_B>C T_{B,c}^*)\le\delta$ uniformly over $\pi\le\pi_0$ and all admissible pool configurations. Then $P_{\mathrm{adj}}$ is a valid finite-sample $p$-value for every admissible report by expert A.
\end{proposition}

Here $C=1$ and $\delta=0$ recover exact search on $\calB_c$, $C>1$ with $\delta=0$ allows a deterministic multiplicative approximation error, and $C=1$ with $\delta>0$ allows a randomized search that misses the true minimum with probability at most $\delta$.

\section{Comparison with individual extreme order statistics}\label{sec:extremes}
Our test in Section~\ref{sec:procedure} assigns a random number to every $k$-element subset of eligible records. A much simpler alternative, directly generalizing the single-record ratio (\ref{pivot}) from Section~\ref{sec:intro}, is to score each individual record instead. In the binary model of Section~\ref{sec:model} with a common pool of $n\ge2k$ records $Z_1,\ldots,Z_n\in\{0,1\}$, we can convert each binary record into an individual randomized $p$-value $P_i\in(0,1)$ by drawing $P_i$ independently from $\Unif(0,1/2)$ whenever $Z_i=1$ and from $\Unif(1/2,1)$ whenever $Z_i=0$. Under the fair null $\pi=1/2$, the resulting $P_1,\ldots,P_n$ are independent standard uniform variables; under an alternative $\pi>1/2$, small values in $(0,1/2)$ occur more frequently than large values in $(1/2,1)$.

Rather than searching over $k$-element subsets, each expert can simply submit its $k$ most extreme individual records, namely the $k$ smallest $P_i$ for expert A and the $k$ largest $P_i$ for expert B. Writing $U_k=P_{(k)}$ and $V_k=1-P_{(n+1-k)}$, and letting $F_k$ denote the $\Beta(k,k)$ distribution function, define
\begin{equation}\label{beta}
 P_{\mathrm{ext}}=F_k\{U_k/(U_k+V_k)\}.
\end{equation}

\begin{proposition}\label{extvalid}
Under the binary model with a common pool of size $n\ge2k$ and the fair null $\pi=1/2$, if each expert must submit $k$ records, then submitting the $k$ smallest values of $P_i$ is weakly dominant for expert A, submitting the $k$ largest is weakly dominant for expert B, and when both experts submit these extreme records, $P_{\mathrm{ext}}$ in (\ref{beta}) is uniformly distributed on $(0,1)$ for every $n\ge2k$.
\end{proposition}

Rejecting the null hypothesis when $P_{\mathrm{ext}}\le\alpha$ thus yields an exact level-$\alpha$ benchmark based on individual order statistics \citep{ditillio26}, without any combinatorial search over $k$-sets. To see how much power this simpler individual-record rule sacrifices compared with our set-based test (\ref{rule}), fix an alternative $\pi>1/2$, and set $z=\pi/(1-\pi)$ and $q_k=F_k^{-1}(\alpha)$.

\begin{proposition}\label{betalim}
For every fixed $k\ge1$, the largest limiting power among all tests based on the $2k$ individually extreme $p$-values that control the type~I error at level $\alpha$ for every common pool size $n\ge2k$ is
\begin{equation}\label{betabound}
 F_k\left\{\frac{zq_k}{1-q_k+zq_k}\right\}.
\end{equation}
The test (\ref{beta}) attains this limit. It coincides with $L_\alpha(z^k)$ when $k=1$, and is strictly smaller than $L_\alpha(z^k)$ for every $k>1$ and $z>1$.
\end{proposition}

Comparing the two limits in Proposition~\ref{betalim}, our set-based test (\ref{rule}) achieves limiting power $L_\alpha(z^k)$, whereas the individual-extremes test (\ref{beta}) achieves only (\ref{betabound}). For every $k>1$ and $z>1$, scoring whole $k$-sets strictly outperforms every valid test based on individual extremes in the limit.

The difference becomes even more striking when $k$ grows and the two models are nearly tied. Suppose the win probability $\pi_k$ approaches $1/2$ as $k$ increases according to $\pi_k/(1-\pi_k)=e^{h/k}$, where $h>0$ is a fixed constant. Under our set-based test, combining $k$ records multiplies the single-record odds $k$ times, so the combined odds remain fixed at $(e^{h/k})^k=e^h$ and the test retains non-trivial power. By contrast, the individual-extremes test inspects only $k$ records at each end of the sample, which is not enough to separate a vanishing advantage of order $1/k$ from a fair coin. Theorem~\ref{local} formalizes this contrast.

\begin{theorem}\label{local}
Suppose $k\to\infty$, $k=o(n^{1/2})$, $m_n=n$, and $R=1$. Under the binary alternative with odds $\pi_k/(1-\pi_k)=e^{h/k}$, the limiting power of our set test with $r=1$ is
\begin{equation}\label{logistic}
 L_\alpha(e^h)=\frac{\alpha e^h}{1-\alpha+\alpha e^h},
\end{equation}
uniformly over the overlap $j$. This is the largest limiting power guaranteed under (\ref{level}), even when the two pools are known to be identical and each expert cites only records favouring its own side. On a common pool, every level-$\alpha$ test observing only the two lists of $k$ individual extremes has limiting power at most $\alpha$, even if $n$ is known.
\end{theorem}

Direct implementation of our set test involves searching over many $k$-record subsets. The next section shows how to find the subset with the smallest random number without first generating random numbers for all subsets.

\section{Practical implementation and exact search}\label{sec:work}
In Section~\ref{sec:procedure}, our set-based test (\ref{rule}) assigns an independent $\Exp(1)$ random number to every eligible $k$-element subset and asks each expert to submit the one carrying the smallest number. In practice, evaluating every eligible subset is infeasible: if expert A has $100$ eligible records and must submit $k=16$, there are $C(100,16)\approx 1.35\times 10^{18}$ eligible subsets. Yet expert A needs only the single subset with the smallest random number, and the statistician needs only to verify that single random number from the $16$ submitted records alone.

The key idea is to generate the first appearances of random $k$-sets in increasing order of their $\Exp(1)$ random numbers, rather than drawing a number for every subset and taking the minimum afterwards. To let the statistician verify a single submitted set without seeing the rest of an expert's pool, we partition all possible $k$-sets into public groups according to their largest record label, and run an independent public sequence of timed draws for each group. Each expert then watches only the groups that can contain its eligible sets and stops at the very first eligible hit, while the statistician checks only the single group identified by the submitted set's largest label. We now give the step-by-step protocol specifying what the public lottery, each expert, and the statistician do.

\textit{Step 1: Public lottery.} Assign label $i$ to record $i$ on A's side, and assign labels $1,\ldots,k$ to B's blanks and $k+i$ to record $i$ on B's side. For each integer $u\ge k$, let $\mathcal{G}_u$ be the group of all $k$-element sets of positive integers whose largest label is $u$; there are $M_u=|\mathcal{G}_u|=C(u-1,k-1)$ such sets. Rather than assigning a random number to every $k$-set in $\mathcal{G}_u$ all at once, the public lottery samples $k$-sets uniformly at random from $\mathcal{G}_u$ one by one with replacement, recording an increasing sequence of times $0<t_{u,1}<t_{u,2}<\cdots$. Starting from time zero, each draw time is obtained by adding an independent $\Exp(M_u)$ waiting time to the previous one, and each draw picks a $k$-set uniformly from $\mathcal{G}_u$ by choosing $k-1$ distinct labels uniformly without replacement from $\{1,\ldots,u-1\}$ and adjoining $u$. All waiting times and draws are independent across groups and sides, and independent of the data. The random number assigned to any $k$-set in $\mathcal{G}_u$ is then defined as the time at which that $k$-set is drawn for the first time. Because the lottery is public, both the experts and the statistician can generate the exact same sequence of timed draws for any group $\mathcal{G}_u$ on demand.

\textit{Step 2: Search by experts A and B.} If $X<k$, expert A concedes. Otherwise, list the expert's eligible labels as $\ell_1<\cdots<\ell_d$, where $d=X$ for A and $d=Y+k$ for B. Only the $d-k+1$ groups $\mathcal{G}_{\ell_k},\ldots,\mathcal{G}_{\ell_d}$ can contain an eligible $k$-set, because the largest label needs at least $k-1$ smaller eligible labels below it. The expert wants to inspect the timed draws from these $d-k+1$ groups together in chronological order and stop at the very first eligible $k$-set. To do so without generating full sequences, the expert simply keeps track of the next draw time of each group, starting with the first draw time $t_{u,1}\sim\Exp(M_u)$ for each $u\in\{\ell_k,\ldots,\ell_d\}$. At each round, the expert picks whichever group has the earliest next draw time and draws a random $k$-set from that group. If all $k$ labels in that set are eligible, the expert stops immediately and submits it. Otherwise, the expert skips it, adds one fresh $\Exp(M_u)$ waiting time to that group alone to get its next draw time, leaves all other groups unchanged, and repeats.

\begin{figure}[!tbp]
\centering
\includegraphics[width=\textwidth]{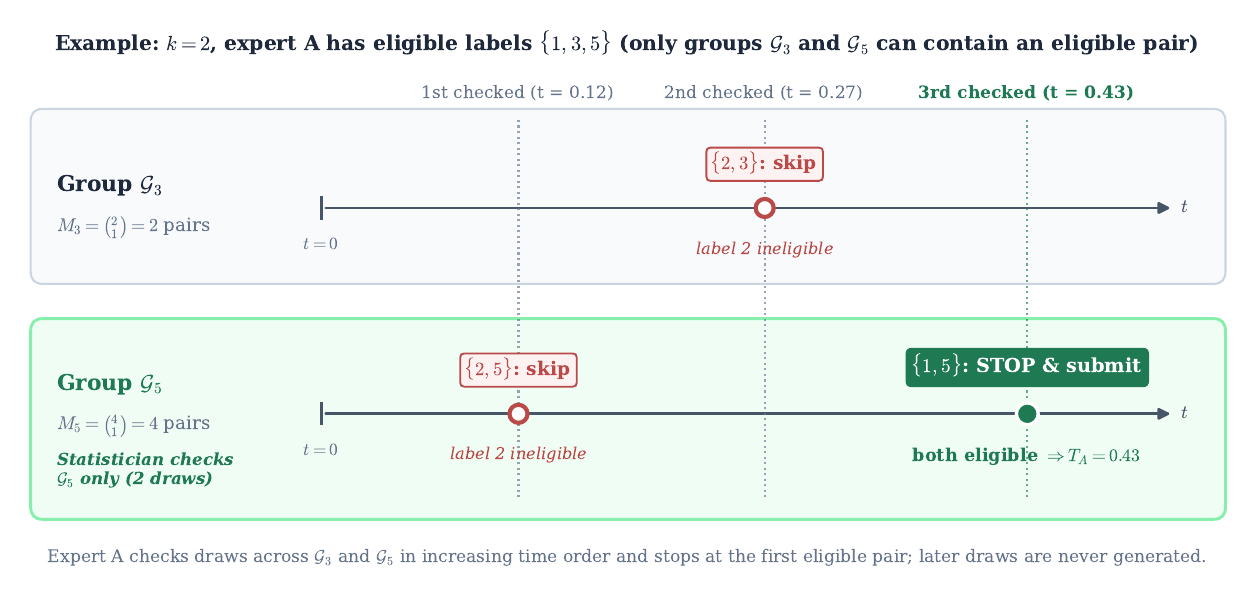}
\caption{Illustration of the exact search and verification protocol for expert A with $k=2$ and eligible labels $\{1,3,5\}$. Expert A watches only the groups $\mathcal{G}_3$ and $\mathcal{G}_5$, inspecting draws across the two timelines in increasing time order: $\{2,5\}$ at $t=0.12$ and $\{2,3\}$ at $t=0.27$ are skipped because label $2$ is ineligible, and the search stops at $\{1,5\}$ at $t=0.43$. To verify the submission, the statistician checks only $\mathcal{G}_5$, taking two draws to recover $T_A=0.43$ without observing any unreported records.}
\label{fig:exact_search}
\end{figure}

Fig.~\ref{fig:exact_search} illustrates this search for $k=2$ when expert A has eligible labels $\ell_1=1$, $\ell_2=3$, and $\ell_3=5$. Only two groups can contain an eligible pair, namely $\mathcal{G}_3$ with $M_3=2$ pairs on the top timeline and $\mathcal{G}_5$ with $M_5=4$ pairs on the bottom timeline. Expert A starts by generating the first draw time for each group: $t_{3,1}=0.27$ on the top timeline and $t_{5,1}=0.12$ on the bottom timeline. Because $0.12<0.27$, A first checks $\mathcal{G}_5$ at the leftmost dotted line $t=0.12$ and draws $\{2,5\}$. Since label $2$ is ineligible, A skips $\{2,5\}$ and adds one $\Exp(4)$ waiting time to $\mathcal{G}_5$ alone, moving its next draw time to $t_{5,2}=0.43$ while $\mathcal{G}_3$ stays at $0.27$. Now $0.27<0.43$, so A next checks $\mathcal{G}_3$ at the middle dotted line $t=0.27$ and draws $\{2,3\}$. Again label $2$ is ineligible, so A skips $\{2,3\}$ and adds one $\Exp(2)$ waiting time to $\mathcal{G}_3$, pushing its next draw time past $0.43$. Finally, A returns to $\mathcal{G}_5$ at the rightmost dotted line $t=0.43$ and draws $\{1,5\}$. Both labels are eligible, so A stops immediately and submits $\{1,5\}$, and no later draws on either timeline are ever generated.

\textit{Step 3: Verification by the statistician.} Each expert submits only the $k$ chosen records, with no draw times and no other records attached. For expert A's submission, the statistician checks that the $k$ records are authentic and eligible, reads off their largest label $u$ to identify the group $\mathcal{G}_u$, and steps through the public draws of $\mathcal{G}_u$ alone from $t=0$ until the submitted $k$-set appears for the first time. That first draw time is $T_A$. In Fig.~\ref{fig:exact_search}, expert A submits only records $1$ and $5$. Seeing largest label $5$, the statistician looks only at the shaded bottom timeline for $\mathcal{G}_5$: the first draw at $t=0.12$ is $\{2,5\}$, which does not match, and the second draw at $t=0.43$ is $\{1,5\}$, which matches. The statistician therefore recovers $T_A=0.43$ in two draws, without ever looking at $\mathcal{G}_3$ or learning $m$, $n$, $X$, or that record $3$ existed. Doing the same for B yields $T_B$, and substituting $T_A$ and $T_B$ into (\ref{rule}) gives $P_{\mathrm{set}}$.

The next theorem confirms that this protocol is mathematically identical to the exhaustive public lottery of Section~\ref{sec:procedure}.

\begin{theorem}\label{thm:exact_equiv}
Conditional on the data, the public lottery in Step~1 assigns independent $\Exp(1)$ random numbers to all distinct unordered $k$-sets on each side, and Steps~2 and~3 yield the exact same joint distribution for $(T_A,T_B)$ and $P_{\mathrm{set}}$ in (\ref{rule}) as the procedure in Section~\ref{sec:procedure}.
\end{theorem}

The reason behind Theorem~\ref{thm:exact_equiv} is simple. Imagine giving each of the $M_u$ sets in $\mathcal{G}_u$ an independent $\Exp(1)$ clock, and resetting a set's clock with a fresh independent $\Exp(1)$ waiting time whenever it rings. The first time a set rings is its $\Exp(1)$ random number; meanwhile, because all $M_u$ clocks are always running, the memoryless property ensures that the time until the next ring is always $\Exp(M_u)$, independent of the past, and every set in $\mathcal{G}_u$ is equally likely to ring next. Generating draws at $\Exp(M_u)$ intervals and picking a $k$-set uniformly at random each time therefore gives every $k$-set in $\mathcal{G}_u$ an independent $\Exp(1)$ first appearance time, even for sets that share records. Because Step~2 checks draws strictly in increasing order of time across all groups that can contain an eligible $k$-set, the first eligible set found is guaranteed to attain the smallest random number over all eligible $k$-sets.

Having established exact equivalence with Section~\ref{sec:procedure}, we next quantify the computational effort required by each expert and by the statistician.

\begin{proposition}\label{prop:work}
Conditional on the eligible labels $\ell_1<\cdots<\ell_d$ with $d\ge k$, the number $N$ of draws inspected in Step~2 up to and including the first eligible set follows a geometric distribution on $\{1,2,\ldots\}$ with mean
\begin{equation}\label{eq:work}
 \E(N\mid \ell_1,\ldots,\ell_d)
 =\frac{\displaystyle\sum_{i=k}^d\binom{\ell_i-1}{k-1}}{\displaystyle\binom dk}.
\end{equation}
For the minimizing report, the statistician inspects at most $N$ draws in Step~3.
\end{proposition}

Formula (\ref{eq:work}) is easy to interpret: every draw across the searched groups is equally likely to land on any set in those groups, so the numerator counts all sets in the searched groups while the denominator counts the eligible ones among them. Each draw is therefore eligible with probability equal to the reciprocal of (\ref{eq:work}), making the number of draws until the first hit geometric. Inspecting $N$ draws requires $d-k+1$ initial waiting times plus one waiting time for each of the $N-1$ misses, and verifying the winning submission takes at most $N$ draws in its single group.

Returning to our opening example with $100$ eligible records and $k=16$, a naive search would evaluate all $C(100,16)\approx 1.35\times 10^{18}$ subsets. Under our protocol, expert A watches only $100-16+1=85$ groups. When the eligible labels are the consecutive integers $1,\ldots,100$, expert A generates $85$ initial waiting times and hits an eligible set on the very first draw, so $N=1$. Even when the same $100$ records carry sparse labels $2,4,\ldots,200$, the expected number of draws inspected is only about $65{,}454$, a tiny fraction of $1.35\times 10^{18}$.

\FloatBarrier
\section{Numerical studies}\label{sec:numerics}
\subsection{Size and power in finite samples}\label{sec:finitepower}
\begin{figure}[!htbp]
\centering
\includegraphics[width=\textwidth]{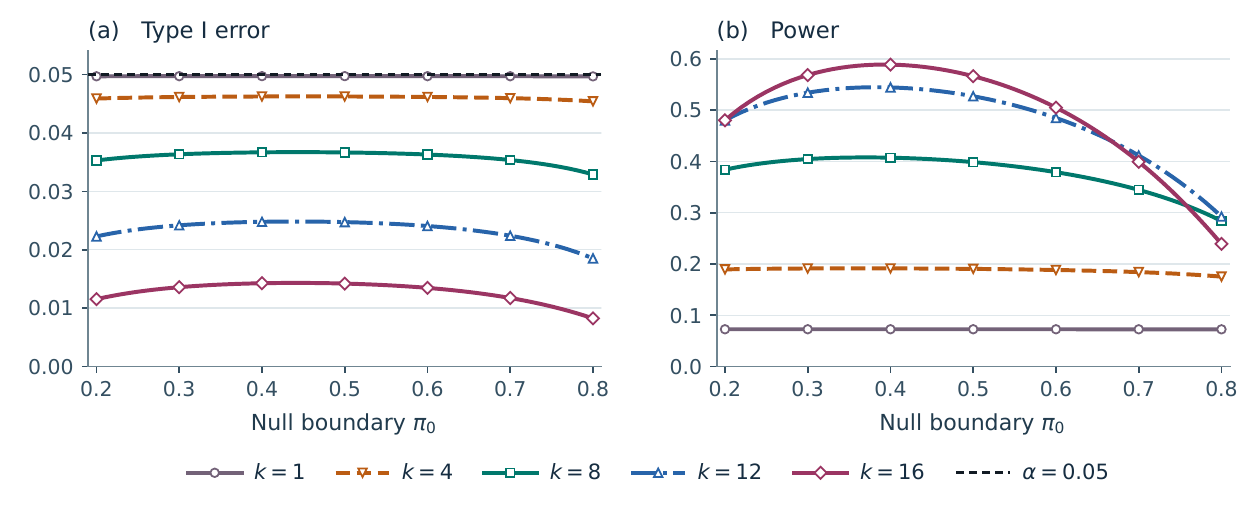}
\caption{Size and power of our set test for $m=200$, $n=150$, $j=50$ and $R=4/3$. In (b) the odds under the alternative are $1.5$ times the null odds.}
\label{fig:finite}
\end{figure}

We begin by studying how the reporting budget $k$ and the null boundary $\pi_0$ affect finite-sample size and power. Recall from Section~\ref{sec:model} that $Z_i \sim \mathrm{Bernoulli}(\pi)$ independently, and we test $H_0: \pi\le\pi_0$ against $H_1: \pi>\pi_0$. Throughout this section, we work at nominal level $\alpha=0.05$, fix $k$ in advance and assume dominant reporting unless stated otherwise. Here experts A and B observe pools $\calA$ and $\calB$ of sizes $m=200$ and $n=150$ with overlap $j=|\calA\cap\calB|=50$, disclosing only $R=4/3$ to the statistician. We vary $\pi_0$ from $0.2$ to $0.8$ and evaluate power at $\pi=\pi_1$ satisfying
\[
 \frac{\pi_1}{1-\pi_1}=1.5\,\frac{\pi_0}{1-\pi_0}.
\]
At $\pi_0=0.5$, for example, this gives $\pi_1=0.6$. Because $R=m/n$, the quantity $D$ in (\ref{D}) remains fixed at $1.5$ across $\pi_0$, so for each $k$ the limiting power $L_\alpha(1.5^k)$ is constant across the horizontal axis of Fig.~\ref{fig:finite}(b). Exact finite-sample rejection probabilities are obtained by averaging the conditional rejection probability $L_\alpha[A_k/\{(Rr)^k B_k\}]$ over the joint distribution of $X$ and $Y$. Since changing a B win to an A win cannot decrease $X$ or increase $Y$, the null rejection probability is maximized on the boundary $\pi=\pi_0$.

Figure~\ref{fig:finite}(a) confirms that our set test controls the type~I error below the nominal $0.05$ level across all values of $\pi_0$ and $k$, becoming more conservative as $k$ grows. The power curves in Fig.~\ref{fig:finite}(b) reveal a clear trade-off in the choice of $k$. At $\pi_0=0.5$, increasing $k$ from $8$ to $16$ lowers size from $0.037$ to $0.014$ while raising power from $0.399$ to $0.566$. At $\pi_0=0.8$, however, the same increase in $k$ reduces power from $0.284$ to $0.239$. Under this alternative $\pi_1=6/7$, so B has an average of only $150/7$ eligible real records, and appending $16$ blanks to such a small pool substantially expands the number of eligible sets available to B. As a result, even when the statistician can check $16$ records per side, requesting only $k=10$ raises power to $0.299$ in this setting.

\begin{table}[!htbp]
\centering
\caption{Size and power as the pools grow, with $\pi_0=0.5$, $\pi_1=0.6$, $R=4/3$ and $j/n=1/3$.}
\label{tab:growing}
\begin{tabular}{@{}rrrrrrr@{}}
\toprule
&&&\multicolumn{2}{c}{$k=8$}&\multicolumn{2}{c}{$k=16$}\\
\cmidrule(lr){4-5}\cmidrule(l){6-7}
$m$ & $n$ & $j$ & Size & Power & Size & Power \\
\midrule
200 & 150 & 50 & 0.037 & 0.399 & 0.014 & 0.566 \\
800 & 600 & 200 & 0.046 & 0.523 & 0.037 & 0.914 \\
3200 & 2400 & 800 & 0.049 & 0.561 & 0.046 & 0.962 \\
12800 & 9600 & 3200 & 0.050 & 0.571 & 0.049 & 0.970 \\
\multicolumn{3}{l}{Limit for fixed $k$} & 0.050 & 0.574 & 0.050 & 0.972 \\
\bottomrule
\end{tabular}
\end{table}

Table~\ref{tab:growing} shows how size and power behave as the pools grow with overlap fraction $j/n=1/3$ at $\pi_0=0.5$ and $\pi_1=0.6$. For $k=16$, power starts at $0.566$ when $(m,n,j)=(200,150,50)$, well below the limiting value of $0.972$ from Theorem~\ref{opt}, but rises to $0.914$ once the pool sizes and overlap are multiplied by four, and both size and power quickly approach their theoretical limits thereafter.

\subsection{Comparison with individual extremes and random sampling}\label{sec:comparisons}
We next compare our set test against benchmarks based on individual extremes and Random sampling at $\pi_0=0.5$ and $\pi_1=0.6$.

The Beta test is the individual-extremes test (\ref{beta}) from Section~\ref{sec:extremes}, which assumes both experts share a common pool.

For a common pool, the oracle likelihood ratio test uses the true pool size $n$ and both complete lists of $k$ individual extremes, maximizing power against $\pi_1$ among all level-$0.05$ tests based on those lists.

For unequal pools, the recalibrated individual-extremes test uses the true pool configuration $(m,n,j)$ to calibrate the statistic $U_k/(U_k+V_k)$ to exact size $0.05$, where $U_k$ is the $k$th smallest value in A's pool and $V_k$ is one minus the $k$th largest in B's pool.

Under random sampling, a trusted third party samples $2k$ distinct records uniformly without replacement from $\calA\cup\calB$, matching our maximum number of checks while assuming direct sampling access, and applies the uniformly most powerful level-$0.05$ binomial test to the number of records with $Z_i=1$. This test rejects when the count exceeds a critical threshold and randomizes on the boundary value so that the rejection probability at $\pi=\pi_0$ equals $0.05$ exactly.

\begin{figure}[!htbp]
\centering
\includegraphics[width=\textwidth]{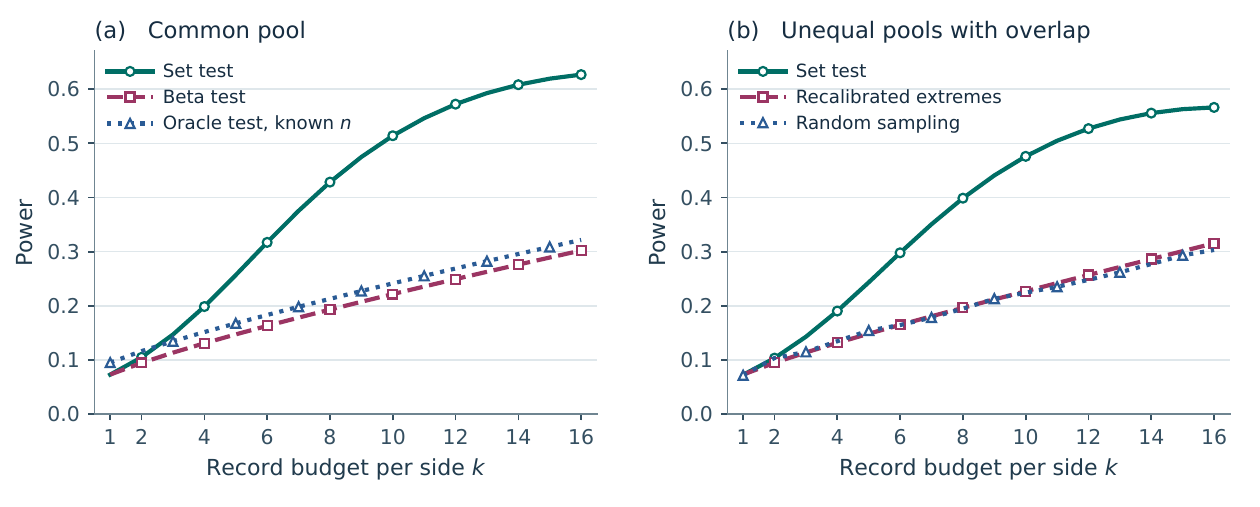}
\caption{Power at $\pi_1=0.6$ for a null boundary of $0.5$. In (a) both experts see the same 200 records. In (b) their pools contain 200 and 150 records, with 50 in common.}
\label{fig:comparisons}
\end{figure}

Figure~\ref{fig:comparisons}(a) considers a common pool of $n=200$ records, where our set test uses $R=1$. For moderate budgets, our set test delivers a substantial gain over both individual-extreme benchmarks: at $k=8$, the Beta test and the Oracle likelihood ratio test attain powers of $0.193$ and $0.213$, respectively, whereas our set test achieves power $0.428$ at size $0.046$.

Figure~\ref{fig:comparisons}(b) returns to the unequal-pool design of Section~\ref{sec:finitepower}, with $m=200$, $n=150$ and $j=50$. Applying the Beta test directly at $k=8$ inflates the type~I error to $0.133$, so we compare against Recalibrated individual extremes and Random sampling. Because the records are independent and identically distributed, Random sampling has the same power in the common-pool setting of Fig.~\ref{fig:comparisons}(a) as in Fig.~\ref{fig:comparisons}(b), and is therefore shown only in panel (b). At $k=8$, Recalibrated individual extremes and Random sampling attain nearly identical powers of $0.196$ and $0.195$, whereas the set test reaches $0.399$.

Consistent with the finite-sample blank effect noted in Section~\ref{sec:finitepower}, the advantage of the set test can reverse when the pool is very small relative to $k$. On a common pool of $n=32$ records with $k=8$, $\pi_0=0.5$ and $\pi_1=0.65$, the set test has power $0.256$, compared with $0.326$ for the Beta test and $0.392$ for the Oracle likelihood ratio test. Conversely, under the regime of Theorem~\ref{local}, the separation between the set test and individual extremes sharpens as $k$ grows. Taking a common pool of $n=16k^3$ records with $\logit(\pi_1)=3/k$, we find that as $k$ increases from $16$ to $64$, the power of our set test remains essentially at its asymptotic limit, moving from $0.512$ to $0.513$ against a limit of $0.514$, whereas the Beta test declines from $0.130$ to $0.084$ toward its limit of $0.05$.

\subsection{Sensitivity to overlap, the size-ratio bound and incomplete search}\label{sec:sensitivity}
We now assess how sensitive our set test is to the unknown pool overlap $j$, to slack in the size-ratio bound $R$ and to incomplete search by expert B. We fix $m=200$, $n=150$, $k=8$, $\pi_0=0.5$ and $\pi_1=0.6$. With $R=4/3$, power is remarkably stable across all $151$ possible overlaps $j\in\{0,\ldots,150\}$, ranging only from $0.396$ to $0.404$; the least favourable overlap is $j=0$ at $k=8$ and $j=150$ at $k=16$. Loosening the size-ratio bound has a much stronger effect. Holding $j=50$ fixed, increasing $R$ from $4/3$ to $1.5$ and then to $2$ lowers power from $0.399$ to $0.231$ and then to $0.036$. At $R=2$, the ratio $D$ in (\ref{D}) drops to $1$, so the finite-sample power of our set test falls below the nominal $0.05$ level.

We next examine the effect of incomplete search when $R=4/3$ and B searches only $120$ of its $150$ records, including $40$ of the $50$ shared records, with the searched subset fixed before outcomes and random numbers are drawn. Without adjustment, omitting part of B's pool inflates the type~I error from $0.037$ to $0.155$. Under a coverage guarantee of $c=0.8$, replacing $R$ by $R/c=5/3$ as in Section~\ref{sec:coverage} restores type~I error control to $0.034$ while delivering power $0.375$. This protection carries a clear cost if B in fact searches all $150$ records: maintaining the same $R/c=5/3$ adjustment then reduces power to $0.126$, because the extra records strengthen B's submission while the test still budgets for a search of only $120$ records.

\subsection{An illustration using human evaluations of large language models}\label{sec:arena}
To illustrate the model-comparison problem from the Introduction, we apply our set test to human evaluations comparing GPT-4-0613 and Claude~1 in \href{https://proceedings.mlr.press/v235/chiang24b.html}{Chatbot Arena} \citep{zhengmt,chiangarena}, with GPT-4 acting as expert A and Claude~1 as expert B. We use all $1{,}157$ anonymous comparisons of this pair retained by the deduplication filter in the public release of 14~August 2024. Among GPT-4 versions, GPT-4-0613 had the most such comparisons with Claude~1. We label the comparisons $1,\ldots,1{,}157$ in release order. The $347$ ties comprise $216$ explicit ties and $131$ votes rating both responses as bad. Following Section~\ref{sec:construction}, we retain their labels but exclude these records from both experts' searches. Among the $810$ decisive comparisons, GPT-4 wins $444$ and Claude~1 wins $366$.

Focusing on the $810$ decisive comparisons, we test $H_0:\pi\le 1/2$, where $\pi$ denotes GPT-4's win probability conditional on a decisive outcome. Both experts inspect the same set of comparisons, so $R=1$ and the recalibrated individual-extremes benchmark coincides with the Beta test. At nominal level $\alpha=0.05$ and budgets $k=4,8,12,16$, we compare our set test against the Beta test, the oracle likelihood ratio test, and random sampling from Section~\ref{sec:comparisons}, with the statistician checking at most $2k$ records for each method. For the oracle likelihood ratio test, we supply the true count $n=810$ and the alternative $\pi_1=0.6$. Because repeated votes from the same users may introduce dependence across comparisons, we treat this as an exploratory illustration conditional on the $810$ decisive outcomes.

Table~\ref{tab:arena} reports each method's conditional rejection probability, averaged over its own internal randomization, alongside its median total computation time across $21$ independent runs on a single thread, excluding human grading and initialization of the random number streams for the three benchmarks. The set test has the highest conditional rejection probability at all four budgets. At $k=12$, it rejects with probability $27.15\%$, compared with $11.42\%$ for the Beta test, $11.91\%$ for the oracle and $11.50\%$ for random sampling.

\begin{table}[!htbp]
\centering
\caption{Conditional rejection probabilities at the $5\%$ level and median total computation times over $21$ runs on Chatbot Arena.}
\label{tab:arena}
\small
\setlength{\tabcolsep}{5pt}
\begin{tabular}{@{}rrrrrrrrr@{}}
\toprule
&\multicolumn{4}{c}{Conditional rejection probability (\%)} &\multicolumn{4}{c}{Total time (ms)}\\
\cmidrule(lr){2-5}\cmidrule(l){6-9}
$k$ & Set & Beta & Oracle & Sampling & Set & Beta & Oracle & Sampling \\
\midrule
 4 & 9.86 & 8.00 & 8.63 & 8.20 & 16.6 & 0.036 & 0.036 & 0.013 \\
 8 & 17.37 & 9.86 & 10.39 & 10.01 & 17.2 & 0.030 & 0.030 & 0.010 \\
 12 & 27.15 & 11.42 & 11.91 & 11.50 & 70.6 & 0.043 & 0.042 & 0.013 \\
 16 & 37.92 & 12.84 & 13.31 & 13.01 & 9879 & 0.044 & 0.043 & 0.013 \\
\bottomrule
\end{tabular}
\end{table}

Across budgets, the median time to initialize the two searches in Section~\ref{sec:work} ranges from $16.4$ to $16.7$ milliseconds, accounting for most of the total at $k=4$ and $8$. At $k=12$, A alone has $C(444,12)\simeq1.05\times10^{23}$ eligible sets. Formula (\ref{eq:work}) gives expected draw counts of $33{,}200$ for A and $290{,}700$ for B. The median total time for both searches and verification is $70.6$ milliseconds. Increasing $k$ to $16$ raises the conditional rejection probability to $37.92\%$ and the median total time to $9.88$ seconds. B's search alone takes a median of $8.98$ seconds, with an expected $2.68\times10^7$ draws compared with $1.55\times10^6$ for A.

\FloatBarrier
\section{Discussion}\label{sec:discussion}
Several broader methodological directions emerge from this framework. First, many modern auditing and evaluation problems involve more than two competing stakeholders, such as comparing multiple predictive models, algorithmic systems, or clinical sites simultaneously. Extending adversarial set selection to multi-party settings, and connecting it to multiple testing and tournament-style model evaluation, would allow a statistician to screen or rank competing claims under tight verification budgets. A related extension concerns sequential or multi-round protocols, in which the statistician adapts the reporting rules or verification effort across rounds as evidence accumulates.

Another important direction lies at the interface of statistical inference and strategic behaviour. Throughout our analysis, we treated the searched pools as exogenous and addressed incomplete search through a worst-case coverage adjustment. In practice, however, search and verification costs directly shape whether experts participate and how thoroughly they inspect their data \citep{kartik}. Integrating explicit cost structures into the testing protocol, or designing incentive-compatible auditing mechanisms that encourage thorough search without relying on a fully trusted third party, could yield substantially tighter power guarantees than worst-case adjustments. Equally important is the problem of adaptive selection before reporting begins: when parties inspect the data to choose which models, subgroups, or hypotheses to contest \citep{chou}, adversarial evidence selection interacts with post-selection inference in ways that remain largely unexplored. Addressing these extensions would further broaden the scope of valid, high-power inference from strategically curated evidence.

\section*{Statement on AI use}
\phantomsection\addcontentsline{toc}{section}{Statement on AI use}
During the preparation of this work, the author used ChatGPT (OpenAI) with \mbox{GPT-6 Astra}, \mbox{GPT-6.2 Astra} and \mbox{GPT-6.3 Astra} to assist with mathematical derivations, literature searches, programming, numerical analysis and manuscript preparation. The author directed this work, reviewed and verified the resulting mathematical arguments and numerical results, and takes full responsibility for the content of the publication.

\phantomsection

\clearpage
\begin{appendices}

\section{An extension to non-binary outcomes}\label{sec:graded}
\subsection{Model and weighted formulation}\label{sec:gradedmodel}
The main text focuses on binary comparisons in which each record $Z_i\in\{0,1\}$ indicates simply which expert wins. In many applications, however, each comparison also records a margin of victory or allows ties. For example, suppose two competing models receive quality scores $s_{Ai}$ and $s_{Bi}$ in $[0,1]$, with higher scores preferred, and define the score difference
\[
 Z_i=s_{Bi}-s_{Ai}\in[-1,1].
\]
Negative values of $Z_i$ favour expert A, positive values favour expert B, larger magnitudes reflect wider margins of victory, and $Z_i=0$ corresponds to a tie.

To see how margins change the reporting lottery, suppose expert A has two wins, $Z_1=-0.8$ and $Z_2=-0.2$, and can report only one. When testing win probabilities as in Section~\ref{sec:procedure}, both wins count equally and each is selected with probability $1/2$. When testing whether A has a higher mean score, however, the first win contributes four times as much to A's total margin as the second. Rescaling each set's public lottery number by its weight modifies the selection probabilities accordingly, so that A selects the stronger win with probability $4/5$.

We retain the simultaneous reporting model of Section~\ref{sec:experiments}. Experts A and B observe pools $\calA$ and $\calB$ of sizes $m$ and $n$ with overlap $j$, and each simultaneously submits at most $k$ verifiable records. The statistician knows an upper bound $R\ge1$ on $m/n$ without knowing $m$, $n$ or $j$. Any shared record takes the same value in both pools. Unless stated otherwise, distinct records are independent draws from a common distribution $F$, and we write $Z\sim F$.

Our motivating score-difference example illustrates two natural testing objectives that fit within a single weighted framework. First, to test whether A's model achieves a higher mean score, we test $H_0:\ \E_F(Z)\ge0$ against $H_1:\ \E_F(Z)<0$. Weighting each win by its margin and assigning zero weight to losses and ties gives
\[
 w_A(z)=(-z)_+,\qquad w_B(z)=z_+,
\]
where $x_+=\max(x,0)$. Letting $\mu_A=\E_F\{w_A(Z)\}$ and $\mu_B=\E_F\{w_B(Z)\}$ denote the unconditional mean weights across all comparisons, including those with zero weight, the identity $Z=w_B(Z)-w_A(Z)$ rewrites the null hypothesis as $\mu_A\le\mu_B$.

Second, to compare how often the two models win in the presence of ties, we set
\[
 w_A(z)=\one\{z<0\},\qquad w_B(z)=\one\{z>0\},
\]
so that $\mu_A$ and $\mu_B$ are the unconditional probabilities of an A win and a B win. Whenever decisive outcomes occur with positive probability, A's conditional win probability is
\[
 \pi=\Prob_F(Z<0\mid Z\ne0)=\frac{\mu_A}{\mu_A+\mu_B},
\]
and the null hypothesis $\pi\le\pi_0$ of Section~\ref{sec:procedure} becomes $\mu_A\le r\mu_B$ with $r=\pi_0/(1-\pi_0)$, reducing again to $\mu_A\le\mu_B$ when $\pi_0=1/2$. Under these weights neither expert may cite a tied record, and as noted in Section~\ref{sec:construction}, $R$ bounds the ratio of the original pool sizes including ties, even though the ratio after excluding ties may exceed $R$.

Both examples are instances of the general composite testing problem
\begin{equation}\label{eq:gradednull}
 H_0:\ \mu_A\le r\mu_B
 \qquad\text{against}\qquad H_1:\ \mu_A>r\mu_B,
\end{equation}
where $r>0$ is a prespecified constant. For a general real-valued outcome, fix a tie value $z_0$ and a non-increasing function $h:\mathbb R\to[-1,1]$ with $h(z_0)=0$ before observing the data, and define
\[
 w_A(z)=\{h(z)\}_+,\qquad w_B(z)=\{-h(z)\}_+.
\]
Because $h$ is single-valued, at most one weight is positive on any record, and for $r=1$ the null hypothesis (\ref{eq:gradednull}) reduces to $\E_F\{h(Z)\}\le0$. Taking $z_0=0$ recovers mean-score comparisons through $h(z)=-z$ on $[-1,1]$ with $r=1$, win-probability comparisons through $h(z)=\one\{z<0\}-\one\{z>0\}$, and comparisons with a tie margin $\gamma>0$ through $h(z)=\one\{z<-\gamma\}-\one\{z>\gamma\}$.

If the outcome satisfies a known bound $|Z-z_0|\le b$ with $b>0$, setting $h(z)=(z_0-z)/b$ on $|z-z_0|\le b$ and clipping it to $[-1,1]$ outside that interval, together with $r=1$, tests the raw mean hypothesis $H_0:\ \E_F(Z)\ge z_0$. For unbounded outcomes, clipping $(z_0-z)/b$ to $[-1,1]$ yields a valid test of the clipped mean, whereas achieving power above $\alpha$ for the unclipped mean without further restrictions is impossible, even without selective reporting.

Proposition~\ref{prop:unbounded} is a special case of the impossibility theorem of \citet{bahadursavage}.

\begin{proposition}\label{prop:unbounded}
Over all distributions with a finite first absolute moment, any level-$\alpha$ test of $\E_F(Z)\ge z_0$ has power at most $\alpha$ at every alternative, even if the statistician observes all records in both finite pools.
\end{proposition}

Proposition~\ref{prop:unbounded} confirms that restricting the weight function $h$ to a bounded range is not an artefact of adversarial reporting. Without a known range bound or additional tail assumptions on $F$, non-trivial power for the unclipped mean cannot be achieved even with full access to both pools.

\subsection{Weighted set test and finite-sample validity}\label{sec:weightedtest}
Returning to expert A's two wins $Z_1=-0.8$ and $Z_2=-0.2$ for $k=1$, let $E_1$ and $E_2$ be their independent $\Exp(1)$ lottery numbers. Dividing each lottery number by its margin weight yields independent exponential random variables $E_1/0.8$ and $E_2/0.2$ with rates $0.8$ and $0.2$. Submitting the smaller adjusted number therefore selects the first win with probability
\[
 \Prob(E_1/0.8<E_2/0.2)=\int_0^\infty 0.8e^{-0.8t}e^{-0.2t}\,dt=\frac{0.8}{0.8+0.2}=\frac45.
\]

To extend this mechanism to general $k$, we define the weight of a $k$-set as the product of its members' weights. Write $w_{ei}=w_e(Z_i)$ for $e\in\{A,B\}$, augment B's pool with $k$ distinct blanks each carrying weight one, and call a $k$-set eligible if all of its members have positive weight. Let $E_e(S)$ be the independent $\Exp(1)$ lottery number assigned to side $e$ and unordered $k$-set $S$ by the public lottery of Section~\ref{sec:construction}, and define
\begin{equation}\label{eq:gradedtime}
 q_e(S)=\prod_{i\in S}w_{ei},\qquad T_e(S)=\frac{E_e(S)}{q_e(S)},
\end{equation}
with the convention $T_e(S)=+\infty$ whenever $q_e(S)=0$. Conditional on the records, the adjusted random number $T_e(S)$ of every eligible set follows an exponential distribution with rate $q_e(S)$.

Each expert submits an eligible $k$-set minimizing $T_e(S)$, with B identifying any blanks used. Upon receiving the two submissions, the statistician verifies the reported records and blank labels, recovers their public lottery numbers, divides each by its verified weight product to obtain $T_A$ and $T_B$, and computes the weighted $p$-value
\begin{equation}\label{eq:gradedtest}
 P_{\mathrm{w}}=\frac{(Rr)^k T_A}{(Rr)^k T_A+T_B}.
\end{equation}
If expert A has fewer than $k$ positive-weight records, A concedes and $P_{\mathrm{w}}=1$. As in Section~\ref{sec:construction}, an invalid submission by A counts as a concession, while an invalid submission by B defaults to the all-blank set.

Let $C_e=\sum_S q_e(S)$ denote the sum of weight products over all available $k$-sets on side $e$, which plays the role of the subset counts $A_k$ and $B_k$ from Section~\ref{sec:procedure} without needing to be known by the statistician. Recalling that $L_\eta(x)=\eta x/(1-\eta+\eta x)$ for $\eta\in(0,1)$, we obtain the following finite-sample guarantee.

\begin{theorem}\label{thm:gradedvalid}
Minimizing $T_e(S)$ in (\ref{eq:gradedtime}) is weakly dominant for each expert. When both experts submit minimizers, for every $\eta\in(0,1)$,
\begin{equation}\label{eq:gradedcond}
 \Prob(P_{\mathrm{w}}\le\eta\mid\text{records})
 =L_\eta\left\{\frac{C_A}{(Rr)^k C_B}\right\}.
\end{equation}
Under $H_0$ in (\ref{eq:gradednull}), if B submits a minimizer, $P_{\mathrm{w}}$ in (\ref{eq:gradedtest}) is a valid finite-sample $p$-value for every admissible report by A, every pair of pool sizes satisfying $m/n\le R$ and every overlap $j$.
\end{theorem}

Write $C(x,k)$ for the number of $k$-element subsets of $x$ objects. When we use the indicator weights $w_A(z)=\one\{z<0\}$ and $w_B(z)=\one\{z>0\}$, every eligible $k$-set has weight one, so $C_A=C(X,k)$, $C_B=C(Y+k,k)$ and $P_{\mathrm{w}}$ reduces directly to $P_{\mathrm{set}}$ in (\ref{rule}). Theorem~\ref{thm:gradedvalid} therefore proves the extension of Theorem~\ref{finite} to ties stated in Section~\ref{sec:construction}, with expert A conceding whenever all comparisons are tied. Identity (\ref{eq:gradedcond}) also explains how the conditional rejection probabilities for our set test in Table~\ref{tab:arena} of Section~\ref{sec:arena} are computed. In that Chatbot Arena example, both experts observe all $1{,}157$ comparisons so that $R=1$, the $347$ ties are excluded from both searches, and the $810$ decisive comparisons consist of $X=444$ wins for A and $Y=366$ wins for B. Substituting these counts with $r=1$, $k=12$ and $\eta=0.05$ into (\ref{eq:gradedcond}) gives
\[
 \frac{\binom{444}{12}}{\binom{444}{12}+19\binom{366+12}{12}}\approx 0.27154,
\]
which averages over the public lottery while holding the observed comparisons fixed.

As in the binary setting of Section~\ref{sec:construction}, when both experts inspect the same pool so that $\calA=\calB$ and we may take $R=1$, finite-sample validity does not require the records to be independent or identically distributed. Writing $Z_{-i}$ for all records in the common pool other than $Z_i$, it suffices that each record satisfies the conditional mean-weight bound below.

\begin{proposition}\label{prop:gradedcommon}
Suppose $\calA=\calB$. Write $Z_{-i}$ for the observations in the common pool other than $Z_i$. If, for every $i\in\calA$,
\begin{equation}\label{eq:gradedcommon}
 \E\{w_A(Z_i)\mid Z_{-i}\}\le r\E\{w_B(Z_i)\mid Z_{-i}\}\quad\text{almost surely},
\end{equation}
then with $R=1$ the finite-sample validity conclusion of Theorem~\ref{thm:gradedvalid} holds.
\end{proposition}

In the score-difference example with $r=1$ and $z_0=0$, condition (\ref{eq:gradedcommon}) reduces to $\E(Z_i\mid Z_{-i})\ge0$ almost surely, and in the general bounded linear case with $r=1$ it becomes $\E(Z_i\mid Z_{-i})\ge z_0$ almost surely. For win-probability comparisons, it requires that the conditional probability of an A win never exceed $r$ times that of a B win, recovering condition (\ref{condition}) when ties are absent. Conversely, when repeated votes from the same users induce dependence that may violate (\ref{eq:gradedcommon}), as in the Chatbot Arena dataset of Section~\ref{sec:arena}, we treat the empirical analysis as exploratory and condition on the observed comparisons.

\subsection{Power and asymptotic optimality}\label{sec:gradedpower}
We next show that the power bound of Theorem~\ref{main} and the asymptotic optimality of Theorem~\ref{opt} carry over to general weighted outcomes once the win odds are replaced by the ratio of mean weights. In our score-difference example, whenever $\mu_B>0$, this ratio is
\[
 \frac{\mu_A}{\mu_B}=
 \begin{cases}
 \E_F\{(-Z)_+\}/\E_F(Z_+), & \text{for mean scores},\\[2pt]
 \Prob_F(Z<0)/\Prob_F(Z>0), & \text{for win probabilities}.
 \end{cases}
\]

Fix the weight function $h$ and boundary constant $r$, and let $\mathcal V_{k,h}(R,\alpha)$ denote the class of simultaneous reporting rules of Section~\ref{sec:experiments} that admit weakly dominant reports and maintain level $\alpha$ across every null law in (\ref{eq:gradednull}) and every admissible pool configuration. Rules in $\mathcal V_{k,h}(R,\alpha)$ may use the full values of all submitted records, not merely their weights. Fix an alternative $F$ and suppose $m_n/n\le R$ with $m_n/n\to\rho\in(0,R]$. Writing $v(\calX,\calY)$ for the rejection probability under dominant reporting as in Section~\ref{sec:powerbound}, define the worst-case power and effective signal ratio by
\[
 \beta_{n,F}(v)=\min_{0\le j\le\min(m_n,n)}\E_{F;m_n,n,j}\{v(\calX,\calY)\},
 \qquad D_h=\frac{\rho}{R}\frac{\mu_A}{r\mu_B},
\]
where the expectation averages over both the records and the randomization, and we set $D_h=+\infty$ with $L_\alpha(+\infty)=1$ when $\mu_B=0<\mu_A$.

\begin{theorem}\label{thm:gradedenvelope}
For every fixed $k\ge1$ and every fixed alternative $F$ in (\ref{eq:gradednull}),
\begin{equation}\label{eq:gradedenvelope}
 \lim_{n\to\infty}\ \sup_{v\in\mathcal V_{k,h}(R,\alpha)}
 \beta_{n,F}(v)=L_\alpha\{\max(1,D_h)^k\}.
\end{equation}
Under dominant reporting, the power of the weighted set test converges to $L_\alpha(D_h^k)$ uniformly over all overlaps $j$.
\end{theorem}

Theorem~\ref{thm:gradedenvelope} shows that whenever $D_h\ge1$, the weighted set test attains the highest possible limiting worst-case power over the unknown overlap $j$ among all valid rules in $\mathcal V_{k,h}(R,\alpha)$, even though competing rules may use the full raw values of the submitted records rather than only their weights. When $D_h<1$, the limiting power bound equals $\alpha$ and is attained trivially by rejecting independently with probability $\alpha$.

Specializing $D_h$ clarifies how outcome dispersion and ties affect power. For mean-score comparisons with $r=1$ and $\mu_B>0$, let $\Delta=-\E_F(Z)$ be A's mean advantage and let $a=\E_F(|Z|)$ be the mean absolute score difference. Because $\mu_A-\mu_B=\Delta$ and $\mu_A+\mu_B=a$, we obtain
\[
 D_h=\frac{\rho}{R}\frac{a+\Delta}{a-\Delta}.
\]
Holding $\Delta>0$ fixed, increasing the dispersion $a$ lowers $D_h$ and reduces the limiting power of the weighted set test, because wider margins inflate both experts' total weights simultaneously, while the optimal power bound stays at $\alpha$ once $D_h\le1$. For win-probability comparisons, any fixed tie probability $\tau=\Prob_F(Z=0)<1$ cancels from $D_h$ because $\mu_A=(1-\tau)\pi$ and $\mu_B=(1-\tau)(1-\pi)$. Ties therefore do not alter the asymptotic power limit, although in finite samples expert A still needs at least $k$ decisive wins to avoid concession, capping finite-sample power at $\Prob\{\Bin(m_n,(1-\tau)\pi)\ge k\}$.

The local asymptotic optimality of Theorem~\ref{local} also extends to weighted outcomes when $k$ grows slowly with $n$. Denoting the local signal parameter by $\lambda>0$ to distinguish it from the weight function $h$, we obtain the following corollary.

\begin{corollary}\label{cor:gradedlocal}
Suppose $m_n=n$, $R=1$, $k\to\infty$ and $k=o(n^{1/2})$. Let $F^{(k)}$ be a sequence of laws for which both mean weights stay bounded away from zero and
\[
 k\log\{\mu_{A,k}/(r\mu_{B,k})\}\longrightarrow\lambda>0,
 \qquad \mu_{e,k}=\E_{F^{(k)}}\{w_e(Z)\}.
\]
Under dominant reporting, the power of the weighted set test converges to $L_\alpha(e^\lambda)$ uniformly over $j$, and
\[
 \lim_{n\to\infty}\ \sup_{v\in\mathcal V_{k,h}(1,\alpha)}
 \beta_{n,F^{(k)}}(v)=L_\alpha(e^\lambda).
\]
\end{corollary}

Thus, even under shrinking alternatives whose weighted log-odds ratio decays at rate $1/k$, the weighted set test continues to achieve the optimal limiting power $L_\alpha(e^\lambda)$ uniformly over all overlaps.

\subsection{Incomplete search by the opponent}\label{sec:gradedcoverage}
When expert B submits its minimizer, any failure by expert A to find its minimum adjusted number can only increase $P_{\mathrm{w}}$ in (\ref{eq:gradedtest}) and therefore preserves type~I error control. By contrast, if expert B misses its minimum, $P_{\mathrm{w}}$ can decrease and inflate the null rejection probability above $\alpha$. As in Section~\ref{sec:coverage}, we separate the fraction of B's pool actually searched from the accuracy of B's search over those records.

Suppose expert B searches at least a fixed subset $\calB_c\subseteq\calB$ of size $s\ge\lceil cn\rceil$, determined before the observations and lottery numbers are drawn, where the statistician knows $0<c\le1$ without knowing $\calB_c$. Because $m/s\le R/c$, replacing $R$ by $R/c$ in (\ref{eq:gradedtest}) restores finite-sample validity whenever B locates the exact minimum adjusted number $T_{B,c}^*$ over eligible sets formed from $\calB_c$ and the $k$ blanks. To formalize this coverage requirement at level $\alpha$, define $\mathcal V_{k,h}^{(c)}(R,\alpha)$ as in Theorem~\ref{coverage} to be the class of dominant-strategy rules that control type~I error under (\ref{eq:gradednull}) for every admissible pool configuration, every such subset $\calB_c$, every admissible report by A, and every B report $T$ satisfying
\[
 \psi(S,T)\le\psi(S,T_c^*)\qquad\text{for every admissible }S,
\]
where $\psi(S,T)$ is the rejection probability given the two reports and $T_c^*$ denotes B's dominant report on $\calB_c$. As before, power is evaluated under full search by both experts.

\begin{corollary}\label{cor:gradedcoverage}
Suppose known constants $C\ge1$ and $0\le\delta<1$ satisfy $\Prob_F(T_B>C T_{B,c}^*)\le\delta$ uniformly over the null laws in (\ref{eq:gradednull}) and all admissible pool configurations. Then for every admissible report by A,
\begin{equation}\label{eq:gradedadj}
 P_{{\mathrm{w}},{\mathrm{adj}}}=\min\left\{1,\ \delta+
 \frac{C(Rr/c)^k T_A}{C(Rr/c)^k T_A+T_B}\right\}
\end{equation}
is a valid finite-sample $p$-value, with $P_{{\mathrm{w}},{\mathrm{adj}}}=1$ if A concedes. Under the fixed-alternative assumptions of Theorem~\ref{thm:gradedenvelope},
\[
 \lim_{n\to\infty}\ \sup_{v\in\mathcal V^{(c)}_{k,h}(R,\alpha)}
 \beta_{n,F}(v)=L_\alpha\{\max(1,cD_h)^k\}.
\]
For $cD_h\ge1$ the test that rejects when $P_{{\mathrm{w}},{\mathrm{adj}}}\le\alpha$ with $C=1$ and $\delta=0$ attains this bound under full search.
\end{corollary}

The multiplicative and additive slack $(C,\delta)$ ensures finite-sample validity of (\ref{eq:gradedadj}) across all significance levels when B searches approximately, while the power limit shows that guarding against a coverage fraction $c$ scales the effective signal ratio $D_h$ by $c$ even when both experts search their full pools.

\subsection{Exact search and verification}\label{sec:gradedsearch}
In the unweighted search protocol of Section~\ref{sec:work}, every eligible $k$-set has weight one, so the first eligible draw immediately terminates the search. With unequal weights, however, an early draw with a small weight can be overtaken by a later draw with a larger weight. Returning to expert A's two wins $Z_1=-0.8$ and $Z_2=-0.2$ for $k=1$, if the first draw arrives at time $0.02$ for the smaller win and the next arrives at time $0.04$ for the larger win, their adjusted numbers are $0.02/0.2=0.10$ and $0.04/0.8=0.05$, so expert A must continue past the first draw and submit the second. A simple branch-and-bound stopping rule handles this without exhaustive enumeration.

\proofpart{Step 1. Public lottery}
Use the exact public lottery of Section~\ref{sec:work}. Record $i$ carries label $i$ for A and $k+i$ for B, whose blanks carry labels $1,\ldots,k$. Group $\mathcal G_u$ consists of the $M_u=C(u-1,k-1)$ sets with largest label $u$. On each side, draw sets uniformly with replacement from each group at independent $\Exp(M_u)$ waiting times, with all streams independent across sides, groups and observations. The first appearance time of a set $S$ is its lottery number $E_e(S)$.

\proofpart{Step 2. Search by the experts}
List the positive-weight labels on one side as $\ell_1<\cdots<\ell_d$, including B's blanks where applicable. If $d<k$, expert A concedes. Otherwise let $Q$ be the product of the $k$ largest weights on that side, which is the largest weight any eligible $k$-set can attain. As in Section~\ref{sec:work}, monitor only the groups $\mathcal G_{\ell_k},\ldots,\mathcal G_{\ell_d}$, which together contain
\[
 M=\sum_{i=k}^d M_{\ell_i}=\sum_{i=k}^d\binom{\ell_i-1}{k-1}
\]
sets, some possibly ineligible. Generate the first waiting time of each monitored group and initialize the current best adjusted number to $t_*=+\infty$.

At each iteration, let $t$ be the earliest next draw time among the monitored groups. Every unseen eligible set has first appearance time at least $t$ and weight at most $Q$, so its adjusted number is at least $t/Q$. The expert therefore stops and submits the current best set as soon as
\begin{equation}\label{eq:gradedstop}
 t\ge Q t_*.
\end{equation}
Otherwise, draw a set $S$ at time $t$. If $S$ is eligible and $t/q_e(S)<t_*$, record $S$ as the current best set and update $t_*=t/q_e(S)$, stopping immediately if $q_e(S)=Q$. Whenever the search continues, advance only the group just drawn by a fresh waiting time and repeat. In our two-win example with $Q=0.8$, the first draw sets $Qt_*=0.8(0.10)=0.08$, so A inspects the second draw at $0.04$, updates $t_*$ to $0.05$, and stops immediately because this set achieves weight $Q$.

\proofpart{Step 3. Verification by the statistician}
Upon receiving a submission, the statistician verifies the submitted records and blank labels, generates draws solely from the group indexed by the largest submitted label, and divides the set's first appearance time by its verified weight product to recover $T_e$. As in Section~\ref{sec:work}, no unreported records are ever inspected, and global minimality is incentivized by weak dominance rather than verified directly.

\begin{proposition}\label{prop:gradedwork}
Conditional on the records, suppose $d\ge k$. The search terminates almost surely and returns the same minimizing set and adjusted number as exhaustive evaluation using the same public lottery. The number $N$ of draws inspected by the expert has a geometric distribution on $\{1,2,\ldots\}$ with
\begin{equation}\label{eq:gradedcost}
 \Prob(N>\ell\mid\text{records})=\left(1-\frac{C_e}{MQ}\right)^\ell
 \quad(\ell\ge1),\qquad
 \E(N\mid\text{records})=\frac{MQ}{C_e}.
\end{equation}
The statistician inspects at most $N$ draws to verify this minimizing submission.
\end{proposition}

Here $N$ counts inspected set draws, while initialization requires generating $d-k+1$ initial waiting times across the monitored groups. When all positive weights equal one, we have $Q=1$ and $C_e=C(d,k)$, so the first eligible draw ends the search and (\ref{eq:gradedcost}) reduces to the unweighted formula (\ref{eq:work}). Holding the eligible labels fixed, weighting multiplies the expected draw count by $Q/\{C_e/C(d,k)\}$, namely the ratio of the maximum eligible set weight to the average eligible set weight; both sparse labels and highly skewed weights can therefore increase search effort.

To evaluate the expected draw count (\ref{eq:gradedcost}) in advance, an expert can compute $C_e$ in $O(dk)$ arithmetic operations and $O(k)$ storage via dynamic programming. Initializing $b_0=1$ and $b_1=\cdots=b_k=0$, and updating $b_s\leftarrow b_s+w b_{s-1}$ in decreasing order $s=k,k-1,\ldots,1$ as each positive weight $w$ is scanned, leaves $b_k=C_e$ after all $d$ weights have been processed.

\subsection{Power and computation time for continuous scores}\label{sec:weightedexample}
We illustrate the finite-sample power and computational cost of the weighted set test in a setting where two models win equally often, so binary win indicators carry no signal, yet one model wins by larger margins. Both experts observe the same $1{,}000$ independent comparisons, labelled $1,\ldots,1{,}000$, and we test $H_0:\ \E_F(Z)\ge0$ at the $5\%$ level with $R=r=1$ and margin weights $w_A(z)=(-z)_+$ and $w_B(z)=z_+$. For each comparison, we draw $U\sim\Unif(0,1)$ and an independent fair coin for the winner, setting $Z=-V$ when A wins and $Z=\lambda V$ when B wins, and compare $V=U$ with $V=U^2$. Under $\lambda=1$ the mean score difference is zero, whereas under $\lambda=2/3$ expert A's average winning margin is $1.5$ times B's while both win probabilities remain $1/2$.

Table~\ref{tab:weighted} reports the null and alternative rejection probabilities, estimated by averaging (\ref{eq:gradedcond}) over $20{,}000$ independent samples, alongside the median total computation time of the exact search-and-verification protocol in Section~\ref{sec:gradedsearch} under the alternative, measured on a single thread.

\begin{table}[!htbp]
\centering
\caption{Testing for a difference in mean scores at the $5\%$ level. Median total times refer to the alternative.}
\label{tab:weighted}
\begin{tabular}{@{}lrrrr@{}}
\toprule
& & \multicolumn{2}{c}{Rejection (\%)} & \\
\cmidrule(lr){3-4}
$V$ & $k$ & Null & Power & Median time (ms)\\
\midrule
$U$ & 4 & 4.89 & 19.92 & 13.2\\
    & 6 & 4.75 & 33.36 & 15.7\\
    & 8 & 4.55 & 48.29 & 51.3\\
\addlinespace[3pt]
$U^2$ & 4 & 4.81 & 19.35 & 13.5\\
      & 6 & 4.57 & 31.46 & 35.7\\
      & 8 & 4.26 & 44.31 & 988.7\\
\bottomrule
\end{tabular}
\end{table}

Table~\ref{tab:weighted} shows that the weighted set test maintains type~I error below $5\%$ throughout while exploiting margin information that binary comparisons cannot detect. Raising $k$ from $4$ to $8$ more than doubles power in both designs, reaching $48.29\%$ for $V=U$ and $44.31\%$ for $V=U^2$. At the same time, the median total time rises from about $13$ milliseconds at $k=4$ to $51.3$ milliseconds for $V=U$ and $0.99$ seconds for $V=U^2$ at $k=8$. The steeper increase under $V=U^2$ occurs because smaller margins reduce $C_B$ while B's $k$ blanks keep the maximum set weight fixed at $Q=1$, increasing the expected draw count $MQ/C_B$ in (\ref{eq:gradedcost}).

\clearpage
\section{Proofs}\label{sec:proofs}
\subsection{Notation and proof of Proposition~\ref{dominant}}\label{sec:dominance}
Throughout this section, we prove the weighted results of Appendix~\ref{sec:graded} first whenever their binary counterparts in the main text follow by direct substitution. To keep the two codings distinct, we write $W_i\in\{0,1\}$ for the binary record denoted by $Z_i$ in the main text, and map it into Appendix~\ref{sec:graded} via
\begin{equation}\label{eq:recode}
 Z_i=1-2W_i,\quad h(z)=\one\{z<0\}-\one\{z>0\},\quad
 w_A(Z_i)=W_i,\quad w_B(Z_i)=1-W_i.
\end{equation}
Under this recoding, $\mu_A=\pi$, $\mu_B=1-\pi$ and $r=\pi_0/(1-\pi_0)$. Every report retains the same indices and information, while $C_A=C(X,k)$, $C_B=C(Y+k,k)$ and $P_{\mathrm{w}}=P_{\mathrm{set}}$. For power upper bounds, we must also accommodate competing rules whose validity is required only under binary laws; Section~\ref{sec:bound} establishes a single upper bound that handles both the binary and weighted classes together.

Because each pool is finite and always permits the empty report, the available report sets $\mathcal S(\calX)$ and $\mathcal T(\calY)$ are finite and non-empty. Expert A can therefore choose a maximizer $S_*\in\mathcal S(\calX)$ of $g_A$ using only $\calX$, and expert B can choose a maximizer $T_*\in\mathcal T(\calY)$ of $g_B$ using only $\calY$. For every realization of the announced rule, the monotonicity of $\phi$ implies that
\[
 \psi(S_*,T)\ge\psi(S,T)\ge\psi(S,T_*)\qquad\text{for all }S\in\mathcal S(\calX),\ T\in\mathcal T(\calY).
\]
Thus $S_*$ and $T_*$ are weakly dominant for A and B, respectively. Moreover, these two inequalities show that for any dominant pair $(S_*,T_*)$, the row minimum $\min_T \psi(S,T)$ is attained at $T_*$ and the column maximum $\max_S \psi(S,T)$ is attained at $S_*$, so
\[
\begin{aligned}
 \max_{S\in\mathcal S(\calX)}\min_{T\in\mathcal T(\calY)}\psi(S,T)
 &=\max_{S\in\mathcal S(\calX)}\psi(S,T_*)=\psi(S_*,T_*)\\
 &=\min_{T\in\mathcal T(\calY)}\psi(S_*,T)
 =\min_{T\in\mathcal T(\calY)}\max_{S\in\mathcal S(\calX)}\psi(S,T).
\end{aligned}
\]
This establishes (\ref{value}).\proofdone

\subsection{Proof of Proposition~\ref{prop:unbounded}}\label{pr:unbounded}
Fix any alternative distribution $F$ with finite first absolute moment and mean $\nu=\E_F(Z)<z_0$. To show that no level-$\alpha$ test can achieve power above $\alpha$ at $F$, we construct a null distribution $F_\varepsilon$ that agrees with $F$ on a finite sample with probability arbitrarily close to one. For $0<\varepsilon<1$, let $F_\varepsilon$ draw from $F$ with probability $1-\varepsilon$ and otherwise return the point mass
\[
 a_\varepsilon=\frac{z_0-(1-\varepsilon)\nu}{\varepsilon}.
\]
Then $F_\varepsilon$ has a finite first absolute moment and mean $(1-\varepsilon)\nu+\varepsilon a_\varepsilon=z_0$, so $F_\varepsilon$ lies in the null hypothesis.

Now couple a sample from $F$ with a sample from $F_\varepsilon$ on the $m+n-j$ distinct indices across both pools. Draw independent observations from $F$ at all $m+n-j$ indices, and independently replace each observation by $a_\varepsilon$ with probability $\varepsilon$, applying the same replacement to any shared record and using the same auxiliary randomization in both experiments. Whenever no index is replaced, the two full datasets are identical, so any level-$\alpha$ test $\varphi\in[0,1]$ makes the same decision on both. By a union bound over the $m+n-j$ distinct indices,
\[
 \E_F(\varphi)
 \le \E_{F_\varepsilon}(\varphi)+\Prob(\text{at least one replacement})
 \le \alpha+(m+n-j)\varepsilon.
\]
Holding $m,n,j$ fixed and letting $\varepsilon\downarrow 0$ yields $\E_F(\varphi)\le\alpha$.\proofdone

\subsection{Proofs of Theorems~\ref{thm:gradedvalid} and~\ref{finite} and Propositions~\ref{prop:gradedcommon} and~\ref{flip}}\label{sec:finite}
We first derive the exact conditional rejection probability (\ref{eq:gradedcond}) from the elementary distribution of the minimum of independent exponential random variables, and then bound its expectation under $H_0$ by pairing each of A's reported indices with B's $k$ blanks.

\proofpart{Step 1. Conditional rejection probability}
Condition on all records in both pools. The $p$-value $P_{\mathrm{w}}$ in (\ref{eq:gradedtest}) is increasing in $T_A$ and decreasing in $T_B$, so minimizing $T_A(S)$ is weakly dominant for A and minimizing $T_B(S)$ is weakly dominant for B, regardless of what the other expert submits. Invalid submissions correspond to $T_A=+\infty$ or the all-blank set for B, neither of which improves upon submitting a minimizer. Let $T_e^*$ denote the minimum adjusted number on side $e$, with $T_A^*=+\infty$ when A has no eligible set. Because B's all-blank set always has weight one, $C_B\ge1$.

When $C_A>0$, the adjusted numbers $T_e(S)=E_e(S)/q_e(S)$ of eligible sets are independent exponential random variables with rates $q_e(S)$, while ineligible sets have $T_e(S)=+\infty$ and $q_e(S)=0$. Their minimum $T_e^*$ is therefore exponential with rate equal to the sum of the rates, namely
\[
 \Prob(T_e^*>t\mid\text{records})
 =\prod_S\exp\{-tq_e(S)\}=\exp(-t C_e),\qquad t\ge0.
\]
Because the public lottery numbers are independent across sides, $T_A^*$ and $T_B^*$ are conditionally independent given the records even when the pools overlap. Setting $d=(Rr)^k(1-\eta)/\eta$, the rejection event $P_{\mathrm{w}}\le\eta$ under dominant reporting is equivalent to $T_B^*\ge dT_A^*$, whose conditional probability is
\[
 \Prob(T_B^*\ge dT_A^*\mid\text{records})
 =\int_0^\infty C_Ae^{-C_A t}e^{-dC_B t}\,dt
 =\frac{C_A}{C_A+dC_B}
 =L_\eta\left\{\frac{C_A}{(Rr)^k C_B}\right\}.
\]
When $C_A=0$, expert A concedes so the rejection probability is zero, which agrees with $L_\eta(0)=0$. This proves (\ref{eq:gradedcond}). When B submits its minimizer, any other admissible report by A can only increase $P_{\mathrm{w}}$. Because $x\mapsto L_\eta(x)$ is increasing and concave on $[0,\infty)$, Jensen's inequality gives
\[
 \Prob(P_{\mathrm{w}}\le\eta)
 \le \E\left[L_\eta\left\{\frac{C_A}{(Rr)^k C_B}\right\}\right]
 \le L_\eta\left\{\frac{\E(C_A/C_B)}{(Rr)^k}\right\}.
\]
Since $L_\eta(1)=\eta$, it remains only to show that $\E(C_A/C_B)\le(Rr)^k$ in both the independent and common-pool models.

\proofpart{Step 2. Pairing A's sets with B's blanks}
For each real index $i\in\calA\cup\calB$, abbreviate $a_i=w_A(Z_i)$ and $b_i=w_B(Z_i)$. For every $k$-set $I\subseteq\calA$, write $a_I=\prod_{i\in I}a_i$ and $b_I=\prod_{i\in I}b_i$, and let $B_{-I}$ be B's total $k$-set weight after deleting the real indices in $I$ while retaining all $k$ blanks. Because the all-blank set remains available, $B_{-I}\ge1$. We claim that
\[
 \frac{C_A}{C_B}=\sum_{\substack{I\subseteq\calA\\|I|=k}}\frac{a_I}{B_{-I}}.
\]
Indeed, if $a_I>0$, then every $i\in I$ satisfies $a_i>0$ and hence $b_i=0$ because $a_i$ and $b_i$ cannot both be positive; deleting the indices of $I$ therefore removes only zero-weight sets from B's pool and leaves $B_{-I}=C_B$. If $a_I=0$, the $I$th term vanishes with either denominator.

Write $Z_{-i}$ for all observations in $\calA\cup\calB$ other than $Z_i$. Under independence, $\E(a_i\mid Z_{-i})=\mu_A\le r\mu_B=r\E(b_i\mid Z_{-i})$, and in the common-pool setting the same inequality is exactly condition (\ref{eq:gradedcommon}). For each $i\in I$, both the denominator $B_{-I}$ and the remaining factors in the numerator depend only on $Z_{-i}$. Letting $H$ denote the product of those remaining factors divided by $B_{-I}$, the tower property of conditional expectation gives
\[
 \E(Ha_i)=\E\{H\E(a_i\mid Z_{-i})\}
 \le r\E\{H\E(b_i\mid Z_{-i})\}=r\E(Hb_i).
\]
Replacing the $k$ factors $a_i$ by $b_i$ one at a time yields $\E(a_I/B_{-I})\le r^k\E(b_I/B_{-I})$.

Next, for any finite set $U$ of real indices, define $B(U)=\sum_{J\subseteq U,\,|J|=k} b_J$. Fix a $k$-set $I\subseteq\calA$ and pair its $k$ elements one-to-one with B's $k$ blanks. Replacing each index of $I$ inside the real pool $\calB\cup I$ by its paired blank produces precisely the pool defining $B_{-I}$, and replaces each weight $b_i\in[0,1]$ by the blank weight one. Since every weight can only increase, $B_{-I}\ge B(\calB\cup I)$, and substituting this bound above gives
\begin{equation}\label{eq:blankbound}
 \E\left(\frac{C_A}{C_B}\right)\le r^k
 \sum_{\substack{I\subseteq\calA\\|I|=k}}
 \E\left\{\frac{b_I}{B(\calB\cup I)}\right\},
\end{equation}
with the convention $0/0=0$ whenever $B(\calB\cup I)=0$, in which case $b_I=0$.

\proofpart{Step 3. A common pool}
When $\calA=\calB$, we have $\calB\cup I=\calB$ for every $I\subseteq\calA$, so every term in (\ref{eq:blankbound}) shares the same denominator $B(\calB)$ and the numerators $b_I$ sum to $B(\calB)$. The sum in (\ref{eq:blankbound}) is therefore at most one, proving Proposition~\ref{prop:gradedcommon} with $R=1$. Under the binary recoding (\ref{eq:recode}), condition (\ref{eq:gradedcommon}) reduces to $p_i\le r(1-p_i)$ where $p_i=\Prob(W_i=1\mid W_{-i})$, which is condition (\ref{condition}), so Proposition~\ref{flip} follows immediately.

\proofpart{Step 4. Independent records and arbitrary overlap}
When distinct records are independent and identically distributed, the weights in $U=\calB\cup I$ are identically distributed and exchangeable for every fixed $I$. All $C(|U|,k)$ subsets $J\subseteq U$ of size $k$ therefore have the same expected share $\E\{b_J/B(U)\}$, and because these shares sum to at most one,
\[
 \E\left\{\frac{b_I}{B(\calB\cup I)}\right\}\le \frac{1}{\binom{|\calB\cup I|}{k}}.
\]
If $m<k$, the sum in (\ref{eq:blankbound}) is empty and $\E(C_A/C_B)=0$. If $k\le m\le n$, then $|\calB\cup I|\ge n$ for every $I$, so the sum is at most $C(m,k)/C(n,k)\le1\le R^k$.

Now suppose $m>n$ and $m\ge k$. Choose a subset $\calA_0\subseteq\calA$ of size $n$ that contains all shared indices $\calA\cap\calB$. For any $k$-set $I\subseteq\calA$, let $t=|I\setminus\calA_0|\in\{0,\ldots,k\}$ count its elements outside $\calA_0$. Every element of $I\setminus\calA_0$ is disjoint from $\calB$, so $|\calB\cup I|\ge n+t$, and there are $C(n,k-t)C(m-n,t)$ such sets $I$. For every feasible $t$ we have $n+t\ge k$, and cancelling factorials gives
\[
 \frac{\binom n{k-t}\binom{m-n}t}{\binom{n+t}k}
 =\binom kt\prod_{i=0}^{t-1}\frac{m-n-i}{n+t-i}
 \le \binom kt\left(\frac{m-n}{n}\right)^t,
\]
where the empty product at $t=0$ equals one. Summing over $0\le t\le k$ by the binomial theorem bounds the sum in (\ref{eq:blankbound}) by $\{1+(m-n)/n\}^k=(m/n)^k\le R^k$. This proves Theorem~\ref{thm:gradedvalid}, and applying the recoding (\ref{eq:recode}) yields Theorem~\ref{finite}. Taking unit weights for wins and zero weights for ties gives the extension to ties in Section~\ref{sec:construction} without altering $m$ or $n$.

Finally, for Section~\ref{sec:finitepower}, the conditional rejection probability at level $\alpha$ is $L_\alpha[A_k/\{(Rr)^k B_k\}]$. Coupling binary outcomes across $\pi$ via independent standard uniforms $U_i$ and setting $W_i=\one\{U_i\le\pi\}$ makes $X$ non-decreasing and $Y$ non-increasing in $\pi$, so the null rejection probability is maximized at $\pi=\pi_0$.\proofdone

\subsection{A common power bound for binary and weighted records}\label{sec:bound}
This subsection establishes the core asymptotic upper bound used to prove Theorems~\ref{main}, \ref{opt}, \ref{coverage}, \ref{local} and~\ref{thm:gradedenvelope} as well as Corollaries~\ref{cor:gradedlocal} and~\ref{cor:gradedcoverage}. The idea is to compare the alternative experiment against a null experiment whose level is controlled at pool sizes $(a,b)$ via the size and coverage constraints, using auxiliary random pools whose inclusion parameters are rescaled between the null and alternative.

Let $F_+$ and $F_-$ be two distributions and consider their mixtures $G_u=uF_++(1-u)F_-$. Let $p_0$ and $p$ denote the mixing probabilities under the null and alternative, with $0<p_0<p<1$. For binary records, $F_+$ and $F_-$ are point masses at one and zero; for weighted records, they will be conditional distributions of the actual observations, so competing rules may still inspect every detail of each submitted record.

Suppose $m=m_n$ satisfies $m/n\le R$ and $m/n\to\rho\in(0,R]$. We allow $k=o(n^{1/2})$, covering both fixed and slowly growing $k$, and allow $F_+,F_-,p_0,p$ to depend on $n$ provided $p_0$ and $p$ remain bounded away from zero and one. Set $c=1$ for ordinary validity or $0<c\le1$ for the coverage requirement of Section~\ref{sec:gradedcoverage}, and write $R'=R/c$. We show that every admissible dominant-strategy rule of level $\alpha$ at $G_{p_0}$ satisfies, uniformly over all such rules,
\begin{equation}\label{eq:disjoint}
 \E_{G_p;m,n,0}(v)\le L_\alpha\{\max(1,d_n)^k\}+o(1),
 \qquad d_n=\frac{m}{R'n}\frac{p/(1-p)}{p_0/(1-p_0)}.
\end{equation}
Because disjoint pools with $j=0$ are always an admissible configuration, (\ref{eq:disjoint}) immediately upper-bounds the worst-case power over the unknown overlap $j$.

\proofpart{Step 1. Admissible null sizes for comparison}
Extend the value $v(\calX,\calY)$ to every pair of pools by the maximin expression $\max_S\min_T\psi(S,T)$ in (\ref{value}), even when $|\calX|/|\calY|>R$; on admissible pairs this agrees with the rejection probability under dominant reporting by weak dominance. For any integer $b\ge1$, define $a=\lfloor R\lfloor b/c\rfloor\rfloor$. We claim that
\begin{equation}\label{eq:embed}
 \E_{G_{p_0};a,b,0}(v)\le\alpha,\qquad a=R'b+O(1).
\end{equation}
When $c=1$, we have $a\le Rb$, so (\ref{eq:embed}) is simply the level-$\alpha$ requirement. For $0<c<1$, embed B's pool $\calY_c$ of size $b$ as a fixed subset of a larger pool $\calY$ of size $\lfloor b/c\rfloor$ disjoint from A's pool $\calX$ of size $a$. Because $\lceil c\lfloor b/c\rfloor\rceil\le b$ and $a/\lfloor b/c\rfloor\le R$, the pair $(\calX,\calY)$ is admissible and $\calY_c$ is a valid covered subset. Let $T_c^*$ be B's dominant report on $\calY_c$; since $T_c^*$ is also available in $\calY$, evaluating each row minimum at $T_c^*$ gives
\[
 v(\calX,\calY_c)
 =\max_{S\in\mathcal S(\calX)}\min_{T\in\mathcal T(\calY_c)}\psi(S,T)
 \le\max_{S\in\mathcal S(\calX)}\psi(S,T_c^*)
 =\psi\{S_*(\calX),T_c^*\},
\]
where the last equality uses A's weak dominance on the admissible pair $(\calX,\calY)$. Taking expectations under $G_{p_0}$ and applying the coverage constraint bounds the right-hand side by $\alpha$, proving (\ref{eq:embed}) even when $a/b>R$.

\proofpart{Step 2. How the probability of avoiding a family of $k$-sets scales}
Fix a finite collection of records and form a random subset $U$ by including each index $i$ independently with probability $1-e^{-xw_i}$, where $w_i>0$ is a fixed rate and $x>0$ is a common scale parameter. Given any family $\mathcal F$ of reports each of size at most $k$, call $U$ safe if $U$ contains no report from $\mathcal F$, and let $V(x)=\Prob_x(U\text{ is safe})$. We prove the scaling inequalities
\begin{equation}\label{eq:avoid}
 V(ux)\ge V(x)^{u^k}\quad(u\ge1),\qquad
 V(ux)\le V(x)^{u^k}\quad(0<u\le1).
\end{equation}
If any indices are always present with probability one, we may delete them from every report in $\mathcal F$ without changing safety. If the empty set then belongs to $\mathcal F$, we have $V\equiv0$ and (\ref{eq:avoid}) is trivial; otherwise $V(x)>0$ for all $x>0$ because $U$ can be empty.

Set $H(x)=-\log V(x)$ and write $\E_x^*$ for expectation conditional on $U$ being safe. For a safe set $U$, let $D(U)$ denote the set of missing indices $i\notin U$ whose addition would break safety. Moving from $x$ to $x+h$ is equivalent to adding each missing index $i\notin U$ independently with probability $1-e^{-hw_i}$, since $e^{-xw_i}e^{-hw_i}=e^{-(x+h)w_i}$. On a finite collection, adding two or more indices has probability $O(h^2)$, while adding only index $i$ has probability $hw_i+O(h^2)$. Hence
\[
 V(x+h)=V(x)\left\{1-h\E_x^*\{\sum_{i\in D(U)}w_i\}+O(h^2)\right\},
\]
and dividing by $hV(x)$ as $h\to0$ gives $H'(x)=\E_x^*\{\sum_{i\in D(U)}w_i\}$. Here $V$ is smooth because it is a finite sum of products of smooth probabilities.

Next, fix any ordering $\sigma$ of the indices and build a safe set sequentially by considering each index in order $\sigma$, including it with probability $1-e^{-xw_i}$ unless doing so would complete a report in $\mathcal F$, in which case we force it out. Every safe set $U$ can arise from this sequential process, and the set $F_\sigma(U)$ of forced exclusions is uniquely determined by $U$ and $\sigma$ because the included indices before any step are simply the preceding members of $U$. Relative to the unconditioned probability of $U$, each forced exclusion replaces the absence factor $e^{-xw_i}$ by one, multiplying the probability of $U$ by $e^{xw_i}$. Since the sequential probabilities over all safe sets sum to one,
\[
 1=V(x)\E_x^*\left\{\exp\left(x\sum_{i\in F_\sigma(U)}w_i\right)\right\},
 \qquad\text{so}\qquad
 H(x)\ge x\E_x^*\{\sum_{i\in F_\sigma(U)}w_i\}
\]
by Jensen's inequality applied to the convex exponential function. Now average the right-hand side over a uniformly random ordering $\sigma$ independent of $U$. For every $i\in D(U)$, choose one report in $\mathcal F$ contained in $U\cup\{i\}$; that report contains $i$ and has at most $k$ members. Whenever $i$ appears last among those members in $\sigma$, all other members are already included when $i$ is reached, so $i$ must be forced out. This occurs with probability at least $1/k$, whence
\[
 H(x)\ge \frac{x}{k}\E_x^*\{\sum_{i\in D(U)}w_i\}=\frac{xH'(x)}{k}.
\]
Therefore $\{H(x)/x^k\}'=\{xH'(x)-kH(x)\}/x^{k+1}\le0$, so $H(x)/x^k$ is non-increasing in $x$. Comparing $H(ux)/(ux)^k$ with $H(x)/x^k$ and exponentiating gives (\ref{eq:avoid}).

\proofpart{Step 3. Scaling both pools simultaneously}
Fix the announced rule and two disjoint finite collections of potential records with their values. Form independent random pools $\calX$ and $\calY$ by the independent inclusion mechanism of Step~2 with scale parameters $\lambda$ for A and $\mu$ for B, and include $k$ additional always-present real records in B's pool. These $k$ fixed records guarantee that B's dominant choice $T_*(\calY)$ minimizes $\psi(S,T)$ against every potential report $S$ by A at once. Indeed, any non-empty A report $S$ has size at most $k\le|\calY|$ and can be offered from a pool consisting solely of $S$, while the empty report can be offered from a one-record pool, so weak dominance applies on an admissible pair with the same B choice $T_*(\calY)$, even when $|\calX|>R|\calY|$.

Now scale the parameters from $(\lambda,\mu)$ to $(u\lambda,w\mu)$ with $u>1$ and $0<w<1$, and set $s=u^k>1$ and $t=w^k\in(0,1)$ satisfying $\alpha s+(1-\alpha)t=1$. Writing $e_0$ and $e_1$ for the expectations of $v(\calX,\calY)$ at $(\lambda,\mu)$ and $(u\lambda,w\mu)$, respectively, we show that
\begin{equation}\label{eq:joint}
 e_1\le\alpha s+st(e_0-\alpha).
\end{equation}
First hold B's pool $\calY$ fixed. For any $z\in(0,1)$, the event $v(\calX,\calY)>z$ holds if and only if $\calX$ contains some report $S$ whose row minimum $\min_T\psi(S,T)$ exceeds $z$. Letting $p_z=\Prob_\lambda\{v(\calX,\calY)>z\mid\calY\}$, applying the first inequality in (\ref{eq:avoid}) to the complement of this event gives
\[
 \Prob_{u\lambda}\{v(\calX,\calY)>z\mid\calY\}
 \le 1-(1-p_z)^s=f_s(p_z).
\]
Integrating over $z\in(0,1)$ and applying Jensen's inequality to the concave function $f_s$ yields
\[
 \E_{u\lambda}\{v(\calX,\calY)\mid\calY\}
 \le\int_0^1 f_s(p_z)\,dz
 \le f_s\{g(\calY)\},
 \qquad\text{where}\quad g(\calY)=\E_\lambda\{v(\calX,\calY)\mid\calY\}.
\]

Next we scale B's pool from $\mu$ to $w\mu$. For any fixed B report $T$, define
\[
 H_B(T)=\E_\lambda\{\max_{S\in\mathcal S(\calX)}\psi(S,T)\},
\]
which depends on $\calY$ only through $T$. Because $T_*(\calY)$ simultaneously minimizes every row across all $\calX$, we have
\[
 g(\calY)=H_B\{T_*(\calY)\}=\min_{T\in\mathcal T(\calY)}H_B(T).
\]
Thus $g(\calY)>z$ holds if and only if $\calY$ contains no report $T$ with $H_B(T)\le z$. Writing $q(z)=\Prob_\mu\{g(\calY)>z\}$, the second inequality in (\ref{eq:avoid}) gives $\Prob_{w\mu}\{g(\calY)>z\}\le q(z)^t$. Since $f_s(0)=0$ and $f_s'(z)=s(1-z)^{s-1}$, integrating by parts gives
\[
\begin{aligned}
 e_0&=\int_0^1 q(z)\,dz,\\
 e_1&\le\E_{w\mu}[f_s\{g(\calY)\}]
 =\int_0^1 f_s'(z)\Prob_{w\mu}\{g(\calY)>z\}\,dz\\
 &\le\int_0^1 s(1-z)^{s-1}q(z)^t\,dz.
\end{aligned}
\]
Now define $q_*(z)=(1-z)^{(s-1)/(1-t)}$, whose integral over $[0,1]$ is $(1-t)/(s-t)=\alpha$ because $\alpha s+(1-\alpha)t=1$. By the elementary weighted arithmetic--geometric mean inequality $x^{1-t}y^t\le(1-t)x+ty$,
\[
 (1-z)^{s-1}q(z)^t=q_*(z)^{1-t}q(z)^t\le(1-t)q_*(z)+tq(z).
\]
Multiplying by $s$ and integrating over $[0,1]$ yields $e_1\le s(1-t)\alpha+st e_0=\alpha s+st(e_0-\alpha)$, proving (\ref{eq:joint}). Because the right-hand side is affine in $e_0$, the same inequality continues to hold after averaging over the announced rule and the potential record values.

\proofpart{Step 4. Comparing pool counts and choosing the null scale}
On disjoint pools, condition on the counts of $+$ and $-$ records on each side, then average over their independent values drawn from $F_+$ and $F_-$ and over the announced rule. By relabelling invariance, this averaged value depends only on the four counts. Adding a record to A's pool expands only $\mathcal S(\calX)$, while adding a record to B's pool expands only $\mathcal T(\calY)$, so the maximin in (\ref{value}) is non-decreasing in both A counts and non-increasing in both B counts. Coupling the existing records identically when a new record is added shows that the averaged expectation shares the same monotonicity.

Set $\epsilon=(kn^{1/2})^{-1/2}$, so that $\epsilon n^{1/2}\to\infty$, $k\epsilon\to0$ and $k=o(\epsilon n)$. For a positive scale $z$ bounded above and away from zero, define
\begin{equation}\label{eq:parameters}
\begin{aligned}
 \lambda_0&=(1-\epsilon)R'zn,&
 \mu_0&=(1+\epsilon)zn,\\
 \lambda_1&=(1+\epsilon)m\,p/p_0,&
 \mu_1&=(1-\epsilon)n\,(1-p)/(1-p_0).
\end{aligned}
\end{equation}
On each side, take $M=n^2$ potential records of type $+$ and $M=n^2$ of type $-$, with independent values from $F_+$ and $F_-$, and assign inclusion rates $p_0/M$ and $(1-p_0)/M$, respectively. Take B's $k$ always-present records independently from $F_-$. For a type with null probability $q_0\in\{p_0,1-p_0\}$ and scale parameter $x=O(n)$, the random count of included potential records is $\Bin(M,1-e^{-xq_0/M})$, which has mean $xq_0+O(1)$ by the elementary inequality $0\le y-(1-e^{-y})\le y^2/2$ and variance at most $xq_0$. Write $e_0$ and $e_1$ for the averaged expectations of $v$ at $(\lambda_0,\mu_0)$ and $(\lambda_1,\mu_1)$.

For the null comparison, set $b=\lceil zn\rceil$ and let $a$ be given by (\ref{eq:embed}). The actual null pool has mean counts $R'znq_0+O(1)$ for A and $znq_0+O(1)$ for B, whereas the auxiliary pool at $(\lambda_0,\mu_0)$ multiplies these leading terms by $1-\epsilon$ and $1+\epsilon$, respectively, giving smaller mean counts for A and larger mean counts for B. Under the alternative, let $q\in\{p,1-p\}$ be the probability of the same type. Because $(1-p)/(1-p_0)\le q/q_0\le p/p_0$, we have
\[
 \lambda_1 q_0\ge(1+\epsilon)mq,\qquad
 \mu_1 q_0\le(1-\epsilon)nq,
\]
so the mean inequalities reverse, meaning the auxiliary pool at $(\lambda_1,\mu_1)$ has larger mean counts for A and smaller mean counts for B than the actual alternative pool. The $k$ always-present records on B's side shift one mean by only $k=o(\epsilon n)$, so every mean gap has magnitude at least a positive constant times $\epsilon n$ for large $n$.

Because every binomial count has variance $O(n)$, Chebyshev's inequality and a union bound show that the desired ordering of all four counts fails with probability at most $O\{1/(n\epsilon^2)\}=o(1)$. Applying monotonicity on the good event and $0\le v\le1$ on its complement gives
\[
 e_0\le\E_{G_{p_0};a,b,0}(v)+o(1)\le\alpha+o(1),\qquad
 \E_{G_p;m,n,0}(v)\le e_1+o(1),
\]
where the $o(1)$ terms are uniform over all rules and depend on the distributions only through $p_0$ and $p$.

Finally, write $\lambda_1/\lambda_0=A/z$ and $\mu_1/\mu_0=B/z$, where
\[
 A=\frac{1+\epsilon}{1-\epsilon}\frac{m}{R'n}\frac p{p_0},
 \qquad B=\frac{1-\epsilon}{1+\epsilon}\frac{1-p}{1-p_0},
\]
both of which stay bounded above and away from zero. If $A\le B$, pick $z\in[A,B]$ so that $\lambda_1\le\lambda_0$ and $\mu_1\ge\mu_0$; coupling the inclusions with common uniform variables decreases A's counts and increases B's counts, giving $e_1\le e_0\le\alpha+o(1)$. If $A>B$, pick $z=\{\alpha A^k+(1-\alpha)B^k\}^{1/k}\in(B,A)$, so that $u=A/z>1$, $w=B/z<1$, $s=u^k$ and $t=w^k$ satisfy $\alpha s+(1-\alpha)t=1$ and $st\le1/\alpha$. Then (\ref{eq:joint}) yields
\[
 e_1\le\alpha s+o(1)
 =\frac{\alpha A^k}{\alpha A^k+(1-\alpha)B^k}+o(1)
 =L_\alpha\{(A/B)^k\}+o(1).
\]
In both cases, $e_1\le L_\alpha[\exp\{(k\log(A/B))_+\}]+o(1)$. Since $k\log(A/B)=k\log d_n+2k\log\{(1+\epsilon)/(1-\epsilon)\}=k\log d_n+o(1)$, $|x_+-y_+|\le|x-y|$, and the derivative of $x\mapsto L_\alpha(e^x)$ is at most $1/4$, replacing $A/B$ by $d_n$ alters the bound by $o(1)$. This proves (\ref{eq:disjoint}).\proofdone

\subsection{Proofs of Theorem~\ref{thm:gradedenvelope} and Corollary~\ref{cor:gradedlocal}}\label{pr:gradedenvelope}
We derive the power upper bound by decomposing each alternative $F$ into its positive-weight and non-positive-weight conditional laws and applying (\ref{eq:disjoint}), then compute the limiting power of the weighted set test via Chebyshev's inequality.

\proofpart{Step 1. Power upper bound for rules using full record values}
Suppose first that $\mu_A>r\mu_B>0$. Set $p=\Prob_F\{h(Z)>0\}\in(0,1)$, and take $F_+$ and $F_-$ in Section~\ref{sec:bound} to be the conditional laws of $Z$ given $h(Z)>0$ and $h(Z)\le0$, respectively. Then $G_p=F$, and for any mixture $G_u=uF_++(1-u)F_-$,
\[
 \E_{G_u}\{w_A(Z)\}=\frac{u\mu_A}{p},\qquad
 \E_{G_u}\{w_B(Z)\}=\frac{(1-u)\mu_B}{1-p}.
\]
Choosing $p_0\in(0,p)$ so that
\begin{equation}\label{eq:boundary}
 \frac{p_0}{1-p_0}=\frac{p}{1-p}\frac{r\mu_B}{\mu_A}
\end{equation}
places $G_{p_0}$ on the null boundary $\E_{G_{p_0}}\{w_A(Z)\}=r\E_{G_{p_0}}\{w_B(Z)\}$. Because Section~\ref{sec:bound} retains the actual conditional observations drawn from $F_+$ and $F_-$, the bound (\ref{eq:disjoint}) applies even to competing rules that inspect the complete values of the submitted records. With $c=1$, its signal ratio is
\[
 d_n=\frac{m_n}{Rn}\frac{\mu_A}{r\mu_B}.
\]
For fixed $k$ and $F$, we have $d_n\to D_h$, which gives the upper bound in (\ref{eq:gradedenvelope}). When $\mu_B=0<\mu_A$, the upper bound $L_\alpha(+\infty)=1$ holds trivially.

For Corollary~\ref{cor:gradedlocal}, apply the same decomposition to $F^{(k)}$, suppressing the superscript $k$ in the weights. Because $0\le w_e(Z)\le1$, we have $p\ge\mu_A$ and $1-p\ge\mu_B$, so $p$ stays bounded away from zero and one. Under the local assumption, $\mu_A/(r\mu_B)\to1$ from above, so (\ref{eq:boundary}) keeps $p_0$ bounded away from zero and one as well. With $m_n=n$, $R=1$ and $k\log d_n\to\lambda$, (\ref{eq:disjoint}) yields the upper bound $L_\alpha(e^\lambda)+o(1)$.

\proofpart{Step 2. Limiting power of the weighted set test}
We treat the fixed-$k$ and local regimes simultaneously. Given any weights $w_1,\ldots,w_d\in[0,1]$ with sum $s=\sum_{i=1}^d w_i$, let $H_i$ denote the sum of products over all ordered $i$-tuples of distinct indices, so that $H_0=1$ and $H_k=k!C$, where $C$ is the sum over unordered $k$-sets. After selecting $i$ distinct indices, the sum of the remaining weights lies between $(s-i)_+$ and $s$. Summing over the next choice gives $(s-i)_+H_i\le H_{i+1}\le sH_i$, and iterating over $i=0,\ldots,k-1$ yields
\begin{equation}\label{eq:symbound}
 \prod_{i=0}^{k-1}(s-i)_+\le k!C\le s^k.
\end{equation}

Let $\bar a$ and $\bar b$ be the sample averages of the real weights in pools $\calA$ and $\calB$, so that the total weights including B's blanks are $s_A=m_n\bar a$ and $s_B=n\bar b+k$. Since the weights lie in $[0,1]$, each has variance at most one, and Chebyshev's inequality gives, for every $\epsilon>0$,
\[
 \Prob\{k\max(|\bar a-\mu_A|,|\bar b-\mu_B|)>\epsilon\}
 \le\frac{k^2}{\epsilon^2}\left(\frac1{m_n}+\frac1n\right)\longrightarrow0
\]
uniformly over the overlap $j$. When both $\mu_A$ and $\mu_B$ stay bounded away from zero, there is a constant $d_0>0$ below both means such that $\min(\bar a,\bar b)\ge d_0$ with probability tending to one uniformly in $j$. On this event, both $s_A$ and $s_B$ grow at least linearly in $n$. Using (\ref{eq:symbound}) and the elementary bound $-\log(1-x)\le2x$ for $0\le x\le1/2$, we obtain for large $n$ that
\[
 0\le k\log s_e-\log(k!C_e)
 \le\sum_{i=0}^{k-1}\frac{2i}{s_e}=O(k^2/n).
\]
Furthermore, B's $k$ blanks shift $k\log(n\bar b)$ by at most $k\log\{1+k/(nd_0)\}\le k^2/(nd_0)=o(1)$, while $|\log\bar a-\log\mu_A|\le|\bar a-\mu_A|/d_0$ and similarly for $\bar b$. Combining these estimates gives
\[
 \log\frac{C_A}{(Rr)^k C_B}=k\log d_n+o_{\mathrm p}(1)
\]
uniformly over $j$, with the event where the logarithm is undefined having probability tending to zero. Because $x\mapsto L_\alpha(e^x)$ has derivative at most $1/4$ and lies in $[0,1]$, substituting this into (\ref{eq:gradedcond}) shows that the rejection probability of the weighted set test is $L_\alpha(d_n^k)+o(1)$ uniformly over $j$. This establishes the stated power limits in both regimes.

Finally, if $\mu_B=0<\mu_A$ under a fixed alternative, then $C_B=1$ almost surely, while the concentration of $\bar a$ around $\mu_A>0$ and (\ref{eq:symbound}) imply $C_A\to\infty$ in probability uniformly over $j$. Hence the limiting power is one, matching the upper bound.

\proofpart{Step 3. Admissibility and attainment}
Theorem~\ref{thm:gradedvalid} guarantees finite-sample validity and weak dominance of the weighted set test, and the independent public lottery is invariant in law under relabelling. To view B's blank-augmented report strictly as a report of at most $k$ real records, assign each eligible real subset of size $d\le k$ the smallest adjusted number among its $C(k,k-d)$ completions by blanks, with the empty report corresponding to the unique all-blank set. Because every completed $k$-set has a unique real part, minimizing over real reports yields the exact same minimum, and naming the chosen blanks allows verification without inspecting unreported records.

The weighted set test therefore belongs to $\mathcal V_{k,h}(R,\alpha)$ and attains the upper bound whenever $D_h\ge1$ as well as in the local regime. When $D_h<1$, rejecting independently with probability $\alpha$ attains the bound $\alpha$.\proofdone

\subsection{Proofs of Theorems~\ref{main} and~\ref{opt}}\label{sec:attain}
To obtain the binary power upper bound, take $F_+$ and $F_-$ in Section~\ref{sec:bound} to be point masses at one and zero with $p=\pi$, $p_0=\pi_0$ and $c=1$. Then $d_n\to D$ in (\ref{eq:disjoint}), using only the binary level constraint (\ref{level}). Under the recoding (\ref{eq:recode}), we have $D_h=D$ and $P_{\mathrm{w}}=P_{\mathrm{set}}$ in (\ref{rule}), so Theorem~\ref{thm:gradedenvelope} yields the uniform power limit (\ref{optlim}) for $D>1$. Combining this with independent rejection at rate $\alpha$ for $D\le1$ proves (\ref{envelope}), and setting $\rho=R=r=1$ gives (\ref{binary}).\proofdone

\subsection{Proofs of Corollary~\ref{cor:gradedcoverage}, Proposition~\ref{approx} and Theorem~\ref{coverage}}\label{pr:coverage}
We establish finite-sample validity under approximate search by a direct union bound, deduce the coverage power limit from Section~\ref{sec:bound}, and prove the one-expert impossibility result by averaging likelihood ratios across independent blocks.

\proofpart{Step 1. Validity under approximate search}
Because the covered subset $\calB_c$ is fixed before observing the records and lottery numbers and satisfies $m/|\calB_c|\le R/c$, Theorem~\ref{thm:gradedvalid} shows that
\[
 P_c=\frac{K T_A^*}{K T_A^*+T_{B,c}^*},\qquad K=(Rr/c)^k,
\]
is a valid finite-sample $p$-value, where $T_A^*$ is A's minimum and $P_c=1$ if A has no eligible set. On the event $G=\{T_B\le C T_{B,c}^*\}$, every eligible report by A satisfies $T_A\ge T_A^*$ and hence
\[
 \frac{CKT_A}{CKT_A+T_B}
 \ge \frac{KT_A}{KT_A+T_{B,c}^*}\ge P_c.
\]
For any $\eta\in[\delta,1)$, neither a concession nor an invalid submission by A can trigger rejection, so a union bound gives
\[
 \Prob_F(P_{{\mathrm{w}},{\mathrm{adj}}}\le\eta)
 \le\Prob_F(P_c\le\eta-\delta)+\Prob_F(G^c)
 \le(\eta-\delta)+\delta=\eta,
\]
without requiring independence between $G$ and $P_c$. For $\eta<\delta$, rejection is impossible because $P_{{\mathrm{w}},{\mathrm{adj}}}\ge\delta$. Substituting (\ref{eq:recode}) into (\ref{eq:gradedadj}) immediately proves Proposition~\ref{approx}.

\proofpart{Step 2. Power bound with guaranteed coverage}
Under full search, applying (\ref{eq:disjoint}) with $R'=R/c$ gives $d_n\to cD_h$ for weighted outcomes via (\ref{eq:boundary}) when $\mu_B>0$, and $d_n\to cD$ for binary outcomes via Section~\ref{sec:attain}. When $\mu_B=0<\mu_A$, the upper bound of one is immediate.

To verify attainment, set $C=1$ and $\delta=0$ in (\ref{eq:gradedadj}). By Step~1, the resulting test has level $\alpha$ against B's minimizing report $T_c^*$ on $\calB_c$ for every admissible report by A. For any other B report $T$ satisfying $\psi(S,T)\le\psi(S,T_c^*)$ pointwise, averaging preserves the level-$\alpha$ bound, so the test belongs to $\mathcal V^{(c)}_{k,h}(R,\alpha)$. Under full search, Theorem~\ref{thm:gradedenvelope} with $R$ replaced by $R/c$ gives limiting power $L_\alpha\{(cD_h)^k\}$, attaining the upper bound whenever $cD_h\ge1$, including $D_h=+\infty$. For $cD_h<1$, rejecting independently with probability $\alpha$ attains $\alpha$. This proves Corollary~\ref{cor:gradedcoverage} and, via (\ref{eq:recode}), the power formula in Theorem~\ref{coverage}.

\proofpart{Step 3. No real records from B}
Let $T_0$ denote the empty report for B, corresponding to the all-blank set in (\ref{rule}). For any pool $\calX$ of $N$ observations, write $M_N(\calX)=\max_S\psi(S,T_0)$. Weak dominance implies $v(\calX,\calY)\le M_N(\calX)$ for every B pool $\calY$ and overlap $j$. Because an expert observing only $\calX$ can always achieve $M_N(\calX)$ against $T_0$, validity when B submits no real records implies $\E_P(M_N)\le\alpha$ for every null pool size $N$ by taking disjoint pools of size $N$ on each side.

This also proves the one-expert statement of Section~\ref{sec:related}. Let $Q$ be any alternative distribution that is absolutely continuous with respect to the null law $P$, and fix the alternative pool size $m$. Under $P$, generate $b$ disjoint blocks of $m$ independent records each, forming a combined pool of size $bm$. Write $M_m^{(i)}$ for the maximum rejection probability using only block $i$, and $L_i$ for the likelihood ratio of $Q^m$ to $P^m$ on block $i$. Because every report available in block $i$ is also available in the combined pool, $M_m^{(i)}\le M_{bm}$ for the same announced rule. By relabelling invariance and change of measure,
\[
 \E_Q(M_m)
 =\frac1b\sum_{i=1}^b\E_P(L_i M_m^{(i)})
 \le \E_P(\bar L_b M_{bm})
 \le\alpha+\E_P(|\bar L_b-1|),\qquad
 \bar L_b=\frac1b\sum_{i=1}^b L_i,
\]
where the last step uses $0\le M_{bm}\le1$ and $\E_P(M_{bm})\le\alpha$. The likelihood ratios $L_1,\ldots,L_b$ are independent and identically distributed with mean one. For any truncation level $K>0$, split $L_i$ into $\min(L_i,K)$ and $(L_i-K)_+$; the truncated average has standard deviation at most $K/b^{1/2}$ and mean $1-\E_P\{(L_1-K)_+\}$, so the triangle inequality gives
\[
 \E_P(|\bar L_b-1|)\le \frac{K}{\sqrt b}+2\E_P\{(L_1-K)_+\}.
\]
Letting $b\to\infty$ and then $K\to\infty$ sends the right-hand side to zero by dominated convergence, giving $\E_Q(M_m)\le\alpha$. Setting $P=\mathrm{Bernoulli}(\pi_0)$ and $Q=\mathrm{Bernoulli}(\pi)$ proves the remaining claim of Theorem~\ref{coverage} and the assertion in Section~\ref{sec:powerbound}.\proofdone

\subsection{Proof of Proposition~\ref{extvalid}}\label{sec:extvalid}
Under the protocol of Proposition~\ref{extvalid}, each expert must submit exactly $k$ records. For any two reports $S$ and $T$, define $u(S)=\max_{i\in S}P_i$ and $v(T)=1-\min_{i\in T}P_i$. Then $u(S)\ge U_k=P_{(k)}$ and $v(T)\ge V_k=1-P_{(n+1-k)}$, with equality when A submits the $k$ smallest $p$-values and B submits the $k$ largest. Because $u/(u+v)$ increases in $u$ and decreases in $v$ and the distribution function $F_k$ is increasing, these extreme reports minimize and maximize $P_{\mathrm{ext}}$ in (\ref{beta}) against every opposing report, making them weakly dominant at every threshold.

Under the fair null $\pi=1/2$, each $P_i$ is an equal mixture of $\Unif(0,1/2)$ and $\Unif(1/2,1)$, hence $P_1,\ldots,P_n$ are independent $\Unif(0,1)$ variables. When both experts submit their extreme records, the order statistics $(U_k,V_k)=(P_{(k)},1-P_{(n+1-k)})$ have joint density
\[
 \frac{n!}{\{(k-1)!\}^2(n-2k)!}\,
 u^{k-1}v^{k-1}(1-u-v)^{n-2k},
 \qquad u,v>0,\quad u+v<1,
\]
since the multinomial coefficient counts the assignments to the two boundary points at $u$ and $1-v$, the $k-1$ observations below $u$, the $k-1$ above $1-v$ and the $n-2k$ in $(u,1-v)$, while the powers give the corresponding probabilities.

Change variables to $b=u/(u+v)$ and $d=u+v$, whose inverse is $u=bd$ and $v=(1-b)d$ with Jacobian determinant $d$. On $(0,1)^2$, the joint density of $(b,d)$ is proportional to
\[
 b^{k-1}(1-b)^{k-1}\,d^{2k-1}(1-d)^{n-2k}.
\]
Because this density factors into separate functions of $b$ and $d$, integrating out $d$ shows that $b\sim\Beta(k,k)$. Hence $\Prob\{F_k(b)\le x\}=\Prob\{b\le F_k^{-1}(x)\}=x$ for every $x\in(0,1)$, so $P_{\mathrm{ext}}\sim\Unif(0,1)$. Taking $k=1$ also establishes (\ref{pivot}) for $n\ge2$, while for $n=1$ the ratio in (\ref{pivot}) reduces directly to $P_1\sim\Unif(0,1)$.

For the composite null $\pi\le1/2$, couple $P_i(\pi)$ and $P_i(1/2)$ using independent $\xi_i,\xi'_i\sim\Unif(0,1)$ for $i=1,\ldots,n$ by setting $P_i(\pi)=\{\xi'_i+\one(\xi_i>\pi)\}/2$. Then $P_i(\pi)\ge P_i(1/2)$ for every $i$, which can only increase $U_k$ and decrease $V_k$. Thus $P_{\mathrm{ext}}$ is stochastically larger at $\pi\le1/2$ than at $\pi=1/2$, confirming that the null rejection probability is maximized at $\pi=1/2$.\proofdone

\subsection{Proof of Proposition~\ref{betalim}}\label{sec:extpower}
Because the statistician observes only the two lists of $k$ extreme $p$-values without knowing $n$, any competing test must maintain level $\alpha$ at every fair null size $N\ge2k$. We derive the limiting joint density of the rescaled extreme lists, compare the alternative at size $n$ against a carefully chosen null size $N_n=\lceil sn\rceil$ via the Neyman--Pearson lemma, and then prove strict dominance of the set test for $k>1$.

\proofpart{Step 1. Limiting densities of the rescaled extreme lists}
Write $a=2\pi$ and $b=2(1-\pi)$, so that $a>b>0$ and $a/b=z$. Under the alternative, each $P_i$ has density $a$ on $(0,1/2)$ and $b$ on $(1/2,1)$. Rescale both extreme lists by $n$, defining
\[
 x_i=nP_{(i)},\qquad y_i=n\{1-P_{(n+1-i)}\},\qquad 1\le i\le k,
\]
using the same factor $n$ when evaluating a null sample of size $N_n$. For any fixed $(\boldsymbol x,\boldsymbol y)$ on the cone $0<x_1<\cdots<x_k$ and $0<y_1<\cdots<y_k$, both $x_k/n$ and $y_k/n$ lie below $1/2$ for all sufficiently large $n$. The finite-sample joint density under the alternative is then
\[
 \frac{n!}{(n-2k)!\,n^{2k}}\,
 a^k b^k\left(1-\frac{a x_k+b y_k}{n}\right)^{n-2k},
\]
because there are $n!/(n-2k)!$ assignments to the $2k$ ordered extreme positions, rescaling contributes $n^{-2k}$, and each of the remaining $n-2k$ observations must fall in $(x_k/n,1-y_k/n)$, which has probability $1-(ax_k+by_k)/n$. As $n\to\infty$ with $k$ fixed, this density converges pointwise to
\[
 g_{a,b}(\boldsymbol x,\boldsymbol y)=a^k b^k\exp(-a x_k-b y_k).
\]
For a uniform null sample of size $N_n=\lceil sn\rceil$ with fixed $s>0$, the same calculation yields
\[
 \frac{N_n!}{(N_n-2k)!\,n^{2k}}
 \left(1-\frac{x_k+y_k}{n}\right)^{N_n-2k}
 \longrightarrow s^{2k}\exp\{-s(x_k+y_k)\}=g_{s,s}(\boldsymbol x,\boldsymbol y).
\]

To verify that $g_{a,b}$ integrates to one and evaluate its ratio tail probabilities, hold $x_k=x$ and $y_k=y$ fixed. Integrating over $0<x_1<\cdots<x_{k-1}<x$ gives the simplex volume $x^{k-1}/(k-1)!$, and similarly for $y_1,\ldots,y_{k-1}$, so the marginal density of $(x_k,y_k)$ is
\[
 \frac{a^k x^{k-1}e^{-a x}}{(k-1)!}\,\frac{b^k y^{k-1}e^{-b y}}{(k-1)!},
 \qquad x,y>0.
\]
Thus $ax_k$ and $by_k$ are independent $\mathrm{Gamma}(k,1)$ random variables, so $g_{a,b}$ is a proper density and $ax_k/(ax_k+by_k)\sim\Beta(k,k)$. For every $c>0$, it follows that
\begin{equation}\label{eq:ratio}
 \Prob_{g_{a,b}}(x_k\le c y_k)
 =\Prob_{g_{a,b}}\left(\frac{a x_k}{a x_k+b y_k}\le\frac{ac}{ac+b}\right)
 =F_k\left(\frac{ac}{ac+b}\right).
\end{equation}

Because both finite-sample densities $f_n$ and their limits $g$ integrate to one and $f_n\to g$ pointwise on the open cone, dominated convergence implies $L_1$ convergence. Specifically, $\min(f_n,g)\to g$ almost everywhere with $0\le\min(f_n,g)\le g$, so dominated convergence gives $\int\min(f_n,g)\to1$ and hence
\[
 \int|f_n-g|=\int\{f_n+g-2\min(f_n,g)\}=2-2\int\min(f_n,g)\longrightarrow0.
\]
Consequently, $|\E_{f_n}(\varphi)-\E_g(\varphi)|\to0$ uniformly over all measurable test functions $\varphi\in[0,1]$, even if $\varphi$ depends on $n$.

\proofpart{Step 2. Choosing the null size and optimality of the Beta test}
Set $c=q_k/(1-q_k)$, choose $s=(ac+b)/(1+c)\in(b,a)$, and define the indicator test $\varphi_*=\one\{x_k\le c y_k\}$. Because $s-b=c(a-s)$, the limiting likelihood ratio simplifies to
\[
 \frac{g_{a,b}(\boldsymbol x,\boldsymbol y)}{g_{s,s}(\boldsymbol x,\boldsymbol y)}
 =K\exp\{-(a-s)(x_k-c y_k)\},\qquad K=(ab/s^2)^k.
\]
Since $a-s>0$, this likelihood ratio is at least $K$ where $\varphi_*=1$ and at most $K$ where $\varphi_*=0$. Moreover, (\ref{eq:ratio}) gives $\E_{g_{s,s}}(\varphi_*)=F_k\{c/(1+c)\}=F_k(q_k)=\alpha$.

Let $\varphi_n$ be any competing test written in the rescaled coordinates. Because we rescale by the same factor $n$ under both laws, dividing the rescaled lists by $n$ recovers the raw input lists at both sizes $n$ and $N_n$. Level-$\alpha$ validity at size $N_n$ and the uniform $L_1$ bound of Step~1 therefore imply $\E_{g_{s,s}}(\varphi_n)\le\alpha+o(1)$. Because $(\varphi_n-\varphi_*)(g_{a,b}-K g_{s,s})\le0$ everywhere, integrating gives
\[
 \E_{g_{a,b}}(\varphi_n)-\E_{g_{a,b}}(\varphi_*)
 \le K(\E_{g_{s,s}}(\varphi_n)-\alpha)\le o(1).
\]
Passing back to the finite-sample alternative density changes both expectations on the left by $o(1)$. Finally, the event $x_k\le c y_k$ is precisely $U_k/(U_k+V_k)\le q_k$, which is the rejection region of the Beta test. By Proposition~\ref{extvalid} it has exact level $\alpha$ at every fair null size, and by (\ref{eq:ratio}) its limiting power is $F_k\{ac/(ac+b)\}=F_k\{zq_k/(1-q_k+zq_k)\}$. This proves both the upper bound and attainment in (\ref{betabound}). Note that the oracle in Section~\ref{sec:comparisons} knows $n$ and is therefore not constrained by comparing $n$ with $N_n$.

\proofpart{Step 3. Strict comparison with the set test}
Define the odds function $H(x)=F_k\{x/(1+x)\}/[1-F_k\{x/(1+x)\}]$ for $x>0$. Since $F_k$ is the distribution function of the $k$th smallest of $2k-1$ independent $\Unif(0,1)$ variables, $F_k(u)$ is the probability that at least $k$ of them lie below $u$. Writing $d_i=C(2k-1,i)$ and substituting $u=x/(1+x)$ into these binomial probabilities gives
\[
 \frac{H(x)}{x^k}=\frac{\sum_{i=0}^{k-1}d_{k+i}x^i}{\sum_{i=0}^{k-1}d_i x^i}.
\]
For $k>1$, the coefficient ratios $r_i=d_{k+i}/d_i$ are strictly decreasing, because
\[
 \frac{r_{i+1}}{r_i}
 =\frac{k-1-i}{k+1+i}\frac{i+1}{2k-1-i}<1,\qquad 0\le i<k-1.
\]
Differentiating $H(x)/x^k$ and pairing each $(i,j)$ term with its symmetric $(j,i)$ term shows that the numerator of its derivative is
\[
 \sum_{0\le i<j\le k-1}(j-i)d_i d_j(r_j-r_i)x^{i+j-1}<0,
\]
while the denominator is strictly positive. Hence $H(x)/x^k$ is strictly decreasing on $(0,\infty)$, so for every $z>1$,
\[
 H(zc)<z^k H(c)=z^k\frac{\alpha}{1-\alpha}.
\]
Because $H(zc)$ and $z^k\alpha/(1-\alpha)$ are the odds of (\ref{betabound}) and $L_\alpha(z^k)$, respectively, converting back to probabilities preserves the strict inequality. When $k=1$, $F_1(u)=u$ and $H(x)=x$, giving equality.\proofdone

\subsection{Proof of Theorem~\ref{local}}\label{sec:local}
We deduce the unknown-overlap limit from Corollary~\ref{cor:gradedlocal}, adapt the count-comparison argument of Section~\ref{sec:bound} to a known common pool of unknown size, and finally bound the chi-squared divergence of a censored sample to show that individual-extreme tests lose all non-trivial power even when $n$ is known.

\proofpart{Step 1. Power and unknown overlap}
Set $p=\pi_k=e^{h/k}/(1+e^{h/k})$ and $q=1-p$. Under (\ref{eq:recode}) with $r=R=1$ and $m_n=n$, the two mean weights are $p$ and $q$, both converging to $1/2$, and $k\log(p/q)=h$. Corollary~\ref{cor:gradedlocal} with $\lambda=h$ therefore gives the uniform limit (\ref{logistic}) for the set test, and the binary upper bound (\ref{eq:disjoint}) with $c=1$, $p_0=1/2$ and $d_n=p/q$ gives the matching upper bound under (\ref{level}).

\proofpart{Step 2. Known common pool of unknown size}
When both experts share one common pool of unknown size, we cannot use disjoint pools, so we exploit the restriction that A may cite only ones and B may cite only zeros. Because the two citable pools are disjoint, adding a one expands only A's reports and adding a zero expands only B's, so the averaged value remains non-decreasing in the count of ones and non-increasing in the count of zeros.

To apply Step~3 of Section~\ref{sec:bound}, fix the available zeros and form one common pool consisting of those zeros together with all potential ones. B's dominant report in this pool uses only zeros and minimizes $\psi(S,T)$ against every report formed from the potential ones; it therefore remains available and minimizing for every subcollection of ones, supplying the common minimizer needed for (\ref{eq:joint}) without adding extra fixed records.

In Step~4 of Section~\ref{sec:bound}, retain only the potential ones for A and potential zeros for B, each with inclusion rate $1/(2M)$, and set $R'=1$, $m=n$ and $p_0=1/2$ in (\ref{eq:parameters}). Up to $O(1)$, the auxiliary mean counts are
\[
 ((1-\epsilon)zn/2,(1+\epsilon)zn/2)
 \qquad\text{and}\qquad ((1+\epsilon)np,(1-\epsilon)nq).
\]
Compare these with the common null pool of size $\lceil zn\rceil$, whose mean counts are both $\lceil zn\rceil/2$, and the alternative pool of size $n$, whose mean counts are $np$ and $nq$. Because the Chebyshev argument uses only the marginal variances of each count, the fact that the two actual counts sum to the pool size does not affect the union bound. Choosing $z$ as in Step~4 gives the upper bound $L_\alpha\{(p/q)^k\}+o(1)=L_\alpha(e^h)+o(1)$, which the set test attains using only each side's own wins and B's blanks.

\proofpart{Step 3. Individual extremes even with known sample size}
To show that no test based on the $2k$ individual extremes achieves limiting power above $\alpha$ even when $n$ is known, we censor every observation outside two narrow tail windows and bound the chi-squared divergence of the censored sample.

Retain every $P_i$ lying in
\[
 I_n=(0,2k/n)\cup(1-2k/n,1),
\]
and replace every observation outside $I_n$ by a single censoring symbol $\star$. For large $n$, the two sub-intervals lie inside $(0,1/2)$ and $(1/2,1)$, respectively. Under the fair null $\pi=1/2$, the count of observations in each sub-interval has mean $2k$, while under the alternative $\pi_k=p$ the means are $4kp$ and $4kq$. For large $k$, all of these means lie in $[3k/2,3k]$ and their variances are at most their means. By Chebyshev's inequality, the probability that either sub-interval contains fewer than $k$ observations is at most $2(3k)/(k/2)^2=24/k\to0$. On the complementary event, both lists of $k$ individual extremes can be reconstructed exactly from the censored data. Running any competing list test when reconstruction succeeds and returning zero otherwise changes its rejection probability by $o(1)$ under both the null and the alternative.

Now set $\delta_k=2p-1=(e^{h/k}-1)/(e^{h/k}+1)=O(1/k)$. For a single censored observation, the likelihood ratio $L_i$ of the alternative to the null equals $1+\delta_k$ on $(0,2k/n)$, equals $1-\delta_k$ on $(1-2k/n,1)$, and equals $1$ on $\star$, because $\star$ has probability $1-4k/n$ under both laws. Thus $\E_0(L_i)=1$ and
\[
 \E_0\{(L_i-1)^2\}=\frac{4k}{n}\delta_k^2.
\]
By independence across the $n$ observations, the full likelihood ratio $L=\prod_{i=1}^n L_i$ satisfies
\[
 \E_0\{(L-1)^2\}=\prod_{i=1}^n\E_0(L_i^2)-1
 =\left(1+\frac{4k}{n}\delta_k^2\right)^n-1
 \le\exp(4k\delta_k^2)-1\longrightarrow0,
\]
since $k\delta_k^2=O(1/k)\to0$. For any test $\varphi\in[0,1]$ based on the censored sample, the Cauchy--Schwarz inequality gives
\[
 |\E_1(\varphi)-\E_0(\varphi)|
 =|\E_0\{(L-1)\varphi\}|
 \le\{\E_0\{(L-1)^2\}\}^{1/2}=o(1).
\]
Applying this bound to the reconstructed test and accounting for the $o(1)$ reconstruction error shows that any level-$\alpha$ test based on the $2k$ individual extremes has power at most $\alpha+o(1)$, even when $n$ is known.\proofdone

\subsection{Proofs of Theorem~\ref{thm:exact_equiv} and Propositions~\ref{prop:gradedwork} and~\ref{prop:work}}\label{sec:lottery}
We verify first that the group-based sampling scheme generates the exact independent exponential public lottery, next that the branch-and-bound stopping rule locates the global minimum almost surely, and finally that the number of inspected draws is geometric conditional on the records.

\proofpart{Step 1. Equivalence of the public lottery}
Condition on the records. Assign every set in a group of size $M_u$ an independent $\Exp(1)$ clock, and whenever a clock rings, reset it with a fresh independent $\Exp(1)$ waiting time. Let $D$ be the first ring time and $J$ the index of the clock that rings. By independence, the joint density of $(D,J)$ is
\[
 \Prob(D\in dx,J=j)/dx=e^{-x}(e^{-x})^{M_u-1}
 =M_u e^{-M_u x}\cdot\frac{1}{M_u},\qquad x>0,
\]
so $D\sim\Exp(M_u)$ is independent of the uniform index $J$. By the memoryless property of the exponential distribution, conditional on $D=x$ and $J=j$, the remaining times $E_i-x$ of all other clocks are still independent $\Exp(1)$ variables, and resetting clock $j$ restores $M_u$ independent unit-rate clocks. By induction, the successive ring gaps are independent $\Exp(M_u)$ variables paired with independent uniform draws with replacement, exactly matching Section~\ref{sec:work}. Because each set's first appearance time is its initial clock time, these first appearance times are independent $\Exp(1)$ random variables across all sets, groups and sides.

\proofpart{Step 2. Exactness of search and verification}
When $d\ge k$, a group $\mathcal G_u$ contains at least one eligible set if and only if $u$ is an eligible label preceded by at least $k-1$ smaller eligible labels. The monitored groups $\mathcal G_{\ell_k},\ldots,\mathcal G_{\ell_d}$ are disjoint, contain all eligible sets, and together comprise $M=\sum_{i=k}^dC(\ell_i-1,k-1)$ sets. Always advancing the group with the smallest next draw time visits all draws from the monitored groups in chronological order. Applying Step~1 to these $M$ clocks combined shows that the combined stream has independent $\Exp(M)$ inter-arrival gaps paired with independent uniform draws over the $M$ monitored sets. The draw times diverge to $+\infty$ almost surely because each gap independently exceeds $1/M$ with probability $e^{-1}$.

When an eligible set $S$ is drawn again at a later time $t>E_e(S)$, the ratio $t/q_e(S)$ exceeds its true adjusted number $E_e(S)/q_e(S)$ and therefore never improves the current best $t_*$. At next draw time $t$, every unseen eligible set has first appearance time at least $t$ and weight at most $Q$, so its adjusted number is at least $t/Q$; once $t\ge Q t_*$, no future draw can beat $t_*$, justifying (\ref{eq:gradedstop}). Moreover, if a draw achieves weight $Q$ and updates $t_*$, then $Qt_*$ equals its appearance time and the next draw time is strictly larger, allowing immediate termination. Because at least one eligible set appears in finite time almost surely and $Qt_*$ is finite and non-increasing thereafter, the search terminates almost surely with the global minimum. To verify this submission, the statistician replays only the draws of the winning group up to the winning set's first appearance; these draws are a subset of the $N$ draws inspected by the expert, and dividing by the verified weight recovers the exact adjusted number.

When all positive weights equal one, the first eligible draw ends the search, so both experts submit the exact minima of the independent exponential lottery numbers from Step~1. If $X<k$, expert A concedes and $P_{\mathrm{set}}=1$ in both procedures, while B can always use the all-blank set. Substituting these minima into (\ref{rule}) proves the exact distributional equivalence in Theorem~\ref{thm:exact_equiv}.

\proofpart{Step 3. Distribution of the number of draws}
Imagine continuing the combined stream of monitored groups past termination, and write $t_i$ and $S_i$ for the $i$th draw time and drawn set, with $q_e(S_i)=0$ when $S_i$ is ineligible. Because the best adjusted number can only decrease and the next draw time strictly increases, the search stops within $\ell$ draws, meaning $N\le\ell$, if and only if the stopping rule (\ref{eq:gradedstop}) is satisfied after $\ell$ draws, that is,
\[
 t_i\le t_{\ell+1}\frac{q_e(S_i)}{Q}\qquad\text{for some }1\le i\le\ell.
\]
Given $t_{\ell+1}=u$, the earlier times $(t_1,\ldots,t_\ell)$ have the same distribution as the order statistics of $\ell$ independent $\Unif(0,u)$ variables. Indeed, multiplying the $\ell+1$ independent $\Exp(M)$ gap densities gives $M^{\ell+1}e^{-Mu}$ on $0<t_1<\cdots<t_\ell<u$, which is constant in $(t_1,\ldots,t_\ell)$, and normalizing by the simplex volume $u^\ell/\ell!$ yields the uniform order-statistic density.

Now pair each unsorted $\Unif(0,u)$ time with an independent uniform set from the $M$ monitored sets. Sorting these pairs by time preserves the independent uniform distribution of the attached sets and leaves the event above unchanged. For one unsorted pair $(t,S)$,
\[
 \Prob\left\{t\le u\frac{q_e(S)}{Q}\,\middle|\, u\right\}
 =\frac1M\sum_S\frac{q_e(S)}Q=\frac{C_e}{MQ},
\]
which does not depend on $u$. Because the $\ell$ unsorted pairs are conditionally independent, $\Prob(N>\ell\mid\text{records})=(1-C_e/(MQ))^\ell$ for every $\ell\ge1$. Summing $\Prob(N>\ell\mid\text{records})$ over $\ell\ge0$ gives $\E(N\mid\text{records})=MQ/C_e$, proving Proposition~\ref{prop:gradedwork}. When all positive weights equal one, $Q=1$ and $C_e=C(d,k)$, yielding (\ref{eq:work}) and Proposition~\ref{prop:work}.

Finally, in the dynamic programming recursion at the end of Section~\ref{sec:gradedsearch}, after scanning a subset of weights, $b_s$ stores the sum of all products of weights over $s$ distinct indices seen so far. When a new weight $w$ arrives, each $s$-fold product either omits $w$ or combines $w$ with an $(s-1)$-fold product of earlier weights, so its new sum is $b_s+w b_{s-1}$. Updating $s=k,k-1,\ldots,1$ in decreasing order ensures that $b_{s-1}$ still holds its previous value when $b_s$ is updated, leaving $b_k=C_e$ after all $d$ weights are processed.\proofdone

\end{appendices}
\end{document}